\documentclass[reprint,nofootinbib,longbibliography,
amsmath,amssymb,aps,prd]{revtex4-2}
\usepackage{threeparttable}
\usepackage{booktabs}
\usepackage[utf8]{inputenc}
\usepackage{amsmath}
\usepackage{amsfonts,dsfont}
\usepackage{mathrsfs}
\usepackage{amssymb}
\usepackage{romannum}
\usepackage{adjustbox}
\usepackage{dcolumn}
\usepackage{graphicx}
\usepackage{bm}
\usepackage[colorlinks=true,linkcolor=blue,urlcolor=blue,filecolor=black,
citecolor=red,pdfstartview=FitV,pdftitle={},pdfsubject={},pdfkeywords={},
pdfpagemode=None,bookmarksopen=true]{hyperref}
\usepackage{xcolor}
\usepackage{multirow}
\usepackage{makecell}
\usepackage{longtable}
\usepackage{capt-of}
\AtBeginDocument{\pagenumbering{arabic}}

\newcommand{\B}{{\cal B}}
\newcommand{\A}{{\cal A}}

\newcommand{\Bc}{\mathcal{B}_c}
\newcommand{\Bdec}{{\mathcal{B}}_{D}}
\newcommand{\ombar}{\bar{\omega}}

\newcommand{\be}{\begin{eqnarray}}
\newcommand{\en}{\end{eqnarray}}

\begin{document}
\preprint{APS/PRD}
\title{\boldmath Topological Diagram Analysis of Two-body Charmed Baryon Decays\\
into Decuplet Baryons}

\author{Hai-Yang Cheng}
\affiliation{Institute of Physics, Academia Sinica, Taipei 11529,
Taiwan, Republic of China}
\author{Ruoli Lu}
\author{Fanrong Xu}
	\email{fanrongxu@jnu.edu.cn}
\affiliation{Department of Physics,
               College of Physics and Optoelectronic Engineering,
               Jinan University,
		Guangzhou 510632, P.R. China}

\begin{abstract}

Charmed-baryon two-body nonleptonic decays with a decuplet baryon in the final
state, $\Bc\to\Bdec\,P$, are studied within the topological diagram
approach (TDA). The flavor-tensor structure reduces the amplitude of every
channel to a linear combination of five topologies, $C',E_1,E_2,E_3,E_h$,
while the K\"orner--Pati--Woo (KPW) theorem leaves a single independent
amplitude in the exact $SU(3)_F$ limit. 
Given that a single amplitude cannot accommodate the measured branching
fractions and, above all, the observed pattern of decay asymmetries, the
decuplet channels offer a clean platform for studying $SU(3)_F$ breaking.
To describe this
breaking we keep the five topological amplitudes independent and let the data
determine their sizes. Fitting each amplitude with independent real $P$- and
$D$-wave coefficients to the 13 available observables gives
$\chi^2_{\min}=31.6$ for three degrees of freedom. A flat direction in the
$E_1$--$E_3$ sector leaves one combination of amplitudes undetermined, and the
affected $\Xi_c^0$ predictions are quoted as ranges. The $\Lambda_c^+$
sector is well described, with all pulls below $1.8\sigma$; the only
significant tension is $\Xi_c^+\to\Delta^{++}K^-$, which accounts for about
$80\%$ of $\chi^2_{\min}$, whereas the $C'$-driven pair
$\Xi_c^+\to\Sigma^{*+}\bar K^0$ and $\Xi_c^+\to\Xi^{*0}\pi^+$ is
compatible with the data within the large experimental uncertainties. The
branching fractions and the Lee--Yang parameters $\alpha$ and $\gamma$ are
predicted for all 55 Cabibbo-favored, singly and doubly Cabibbo-suppressed
channels; two of them, $\Lambda_c^+\to\Sigma^{*+}\eta'$ and
$\Xi_c^0\to\Xi^{*0}\eta'$, are kinematically forbidden and are marked as
such. The enhanced $\eta'$ rates predicted for the remaining channels, and the
asymmetries of the unmeasured $\Xi_c^0$ modes, provide stringent tests of the
framework.

\end{abstract}

\maketitle

\section{Introduction}
\label{sec:intro}

In recent years remarkable progress has been achieved in the study of
charmed-baryon weak decays. An increasing number of two-body and three-body
hadronic decays have been measured at BESIII, Belle, and LHCb, and the
measured observables include not only branching fractions but also
polarization-related quantities such as the decay asymmetry parameters
\cite{Li:2025nzx}. These experimental developments provide valuable
opportunities for theoretical studies of charmed-baryon physics, which remain
challenging because the strong coupling at the charm scale does not admit a
solid perturbative expansion \cite{Cheng:2021qpd}.

Among various frameworks, the topological diagram approach (TDA) offers an
intuitive and systematic phenomenological description of two-body hadronic
weak decays of charmed baryons. In the TDA only the weak interactions are
explicitly depicted, while the strong-interaction effects, including gluon
exchanges and final-state rescattering, are absorbed into the definitions of
the topological amplitudes. The framework has been applied successfully to
decays with an octet baryon and a pseudoscalar or vector meson, $\Bc\to\B_8 P$
\cite{Zhong:2024zme,Zhong:2024qqs,Cheng:2024lsn,Cheng:2025oyr} and
$\Bc\to\B_8 V$ \cite{Wu:2026bvc}. The topological parameters in each case are
determined by global fits to the data. The
K\"orner--Pati--Woo (KPW) theorem \cite{Korner:1970xq,Pati:1970fg} plays an
important role in reducing the number of independent amplitudes; its dynamical
basis has, however, recently been called into question \cite{Wang:2026kpw}.

Compared with the octet-baryon final states, the decays with a decuplet
baryon, $\Bc(\bar{\mathbf 3})\to\Bdec(\mathbf{10})\,P$, are less explored
theoretically. 
Early theoretical studies of decuplet decays within topological diagrams
was performed by Kohara \cite{Kohara:1991ug}
and Chau, Cheng, and Tseng
(CCT) in Ref. \cite{Chau:1995gk}.
Recently reference \cite{Wang:2024nxb} analyzed these channels in the
$SU(3)_F$ limit and beyond using flavor symmetry, and
Ref.~\cite{Geng:2025wfi} studied the same decays with first-order
$SU(3)_F$-breaking corrections. On the experimental side, the measured modes
include $\Lambda_c^+\to\Delta^{++}K^-$, $\Lambda_c^+\to\Sigma^{*+}\pi^0$,
$\Lambda_c^+\to\Sigma^{*0}\pi^+$, $\Lambda_c^+\to\Sigma^{*+}\eta$,
$\Lambda_c^+\to\Xi^{*0}K^+$, $\Xi_c^+\to\Sigma^{*+}\bar K^0$,
$\Xi_c^+\to\Delta^{++}K^-$, and $\Xi_c^0\to\Omega^- K^+$
\cite{ParticleDataGroup:2026pmf,BESIII:2024mbf,Li:2025nzx}. The data set has
now reached a size that warrants a comprehensive global analysis within the
TDA framework.

In this work we extend the TDA studies of $\Bc\to\B_8 P$ decays
\cite{Zhong:2024zme,Zhong:2024qqs,Cheng:2024lsn,Cheng:2025oyr} to the decuplet final states.
The flavor-tensor structure reduces the amplitude of each channel to a
linear combination of five topological amplitudes,
$C',E_1,E_2,E_3,E_h$~\cite{Wang:2024nxb}. In the exact $SU(3)_F$ limit the
KPW theorem imposes $C'=E_3=E_h=0$ and
$E_2=-E_1$, leaving a single independent amplitude. As detailed in
Sec.~\ref{sec:num}, this one-amplitude parametrization is decisively
excluded by the data: it cannot reproduce the observed pattern of decay
asymmetries and yields a far worse fit. The data thus provide clear
evidence for $SU(3)_F$ breaking. To explore the breaking effects, we keep
all five amplitudes independent. Our global fit serves a dual purpose: it
determines the phenomenological amplitudes and it tests flavor $SU(3)$
symmetry, with the breaking effects absorbed into the five amplitudes
themselves, without the extra parameters or breaking-induced topologies
required when linear $SU(3)_F$ breaking is implemented explicitly
\cite{Geng:2025wfi,Wang:2024nxb}. Each amplitude is parametrized by an
independent real $P$-wave and $D$-wave coefficient, leading to 10 real
parameters. We fit these parameters to the 13 available observables, assess
the quality of the fit, and predict the branching fractions together with
the Lee--Yang parameters $\alpha$ and $\gamma$ (with $\beta=0$ for real
amplitudes) for all 55 channels of the Cabibbo-favored (CF), singly
Cabibbo-suppressed (SCS), and doubly Cabibbo-suppressed (DCS) modes.

This paper is organized as follows. In Sec.~\ref{sec:kin} we introduce the
kinematics and the relevant observables. The TDA framework and the decay
amplitudes are presented in Sec.~\ref{sec:top}. The numerical analysis,
including the fitting strategy, the fitted parameters, the comparison with
experiment, and the predictions, is given in Sec.~\ref{sec:num}. A summary is
presented in Sec.~\ref{sec:sum}.
Finally, comparisons with other theoretical groups are made in Appendix ~\ref{app:cmp}.

\section{Kinematics and observables}
\label{sec:kin}

The amplitude of the two-body decay $\Bc\to\Bdec P$ is written as
\begin{equation}
\A(\Bc\to \Bdec P)= i q_\mu \ombar^\mu (C+D\gamma_5)u\,,
\label{eq:amp}
\end{equation}
with the Rarita--Schwinger vector spinor $\omega^\mu$ of the decuplet baryon,
where $C$ ($D$) denotes the $P$-wave ($D$-wave) amplitude. The decay width
and the Lee--Yang parameters read
\begin{equation}
\begin{split}
\Gamma &= \frac{p_c}{16\pi m_i^2}
\frac{Q_+\, Q_-}{3m_f^2}
\left[Q_+ |C|^2+ Q_- |D|^2\right],\\
\alpha &= -\frac{2\kappa\,{\rm Re}(C^* D)}{|C|^2 +\kappa^2|D|^2},\quad
\beta  = -\frac{2\kappa\,{\rm Im}(C^* D)}{|C|^2 +\kappa^2 |D|^2},\\
\gamma &=  \frac{|C|^2 -\kappa^2|D|^2}{|C|^2 +\kappa^2 |D|^2},
\end{split}
\label{eq:obs}
\end{equation}
where $p_c$ is the c.m.\ momentum,
$\kappa=p_c/(E_f+m_f)
=\sqrt{(E_f-m_f)/(E_f+m_f)}$,
$Q_{\pm}=M_{\pm}^2-m_P^2$, $M_{\pm}=m_i \pm m_f$,
$p_c= \frac{1}{2m_i} \lambda^{1/2}(m_i^2,$ $m_f^2,m_P^2)$ and
$\lambda(x,y,z)=x^2+y^2+z^2-2xy-2xz-2yz$.

The reduced amplitudes $C$ and $D$ carry dimensions of inverse mass and are
quoted in units of $10^{-6}\,\mathrm{GeV}^{-1}$ throughout. With this
normalization Eq.~\eqref{eq:obs} returns $\Gamma$ in GeV, and the branching
fraction follows as $\mathcal{B}=\tau\Gamma/\hbar$ with
$\hbar=6.582\times10^{-10}$ GeV\,fs; no further factor enters. Numerically
$|C|,|D|=O(10^{-6})\,\mathrm{GeV}^{-1}$, which corresponds to
$\Gamma=O(10^{-13})$ GeV for the measured modes. The CKM matrix elements are
not absorbed into $C$ and $D$: the coefficients of
Tables~\ref{tab:CFamp}--\ref{tab:DCSdecay} have the common factor of each
CKM class removed ($V^*_{cs}V_{ud}$ for the CF, $V^*_{cd}V_{ud}$ for the SCS,
and $V^*_{cd}V_{us}$ for the DCS modes), and the corresponding product is
restored channel by channel when the branching fractions are computed.

The definitions of Eqs.~\eqref{eq:obs} 
coincide with those
adopted in earlier studies of $1/2^+\to 3/2^+$ decays. The width is identical
to the one obtained in the helicity framework of Ref.~\cite{Zeng:2025omc},
which starts from the same amplitude of Eq.~\eqref{eq:amp}, and to Eq.~(B2) of
Ref.~\cite{Cheng:1997zz} after the corrections given in its
erratum, where the width is written as
$\Gamma=p_c^3(Q_+|C|^2+Q_-|D|^2)/(12\pi m_f^2)$; the two forms are related by
$p_c^2=Q_+Q_-/(4m_i^2)$. The asymmetry parameter quoted in
Eq.~(B2) of Ref.~\cite{Cheng:1997zz} reproduces Eq.~\eqref{eq:obs} once the
two partial-wave amplitudes are interchanged. The Lee--Yang parametrization of
$1/2^+\to 3/2^+$ decays goes back to Ref.~\cite{Xu:1992sw}, where
$\alpha=2{\rm Re}(BD^*)/(|B|^2+|D|^2)$ is defined with the kinematic factor
$\rho=\sqrt{(E_f-m_f)/(E_f+m_f)}=\kappa$ absorbed into the $D$-wave amplitude
$D$. When comparing such expressions it should be kept in mind that the
relative sign of the two partial-wave amplitudes is a matter of convention,
since $D\to-D$ leaves $\Gamma$ and $\gamma$ unchanged while flipping the
signs of $\alpha$ and $\beta$. Reference~\cite{Geng:2025wfi} employs the
amplitude $(P_0-D_0\gamma_5)$, which corresponds to $D_0=-D$ in our notation;
its $\alpha=2\xi{\rm Re}(P_0D_0^*)/(|P_0|^2+\xi^2|D_0|^2)$ with
$\xi=\kappa$, together with $\beta=0$ for real amplitudes, is then consistent
with Eq.~\eqref{eq:obs}, while its
$\gamma=(-|P_0|^2+\xi^2|D_0|^2)/(|P_0|^2+\xi^2|D_0|^2)$ carries the opposite
sign; the values of $\gamma$ of Ref.~\cite{Geng:2025wfi} listed in
Tables~\ref{tab:gengCF}--\ref{tab:gengDCS} are shown after the sign flip.
The phase conventions used throughout are those of Eq.~\eqref{eq:obs}:
Eqs.~\eqref{eq:amp}--\eqref{eq:obs} fix the normalization of the amplitude,
the kinematic factor $\kappa$, and the three Lee--Yang parameters, so that no
external convention is required to reproduce the numbers quoted below.

To compute the branching fractions we use the charmed-baryon lifetimes
\cite{ParticleDataGroup:2026pmf}
\begin{equation}
\begin{split}
&\tau(\Lambda_c^+)=(202.6\pm 1.0)\,\mathrm{fs},\qquad
\tau(\Xi_c^+)=(453\pm 5)\,\mathrm{fs},\\
&\tau(\Xi_c^0)=(150.0\pm 1.7)\,\mathrm{fs}\,.
\end{split}
\label{eq:life}
\end{equation}

Since the present fit uses only the magnitudes of the partial-wave amplitudes
(all parameters real), the Lee--Yang parameter
$\beta=-2\kappa\,{\rm Im}(C^*D)/(\cdots)$ vanishes identically.
Predictions for $\mathit{CP}$-violating observables therefore cannot be
addressed at this stage; they require the relative phases of the partial-wave
amplitudes.

\section{Topological diagrams}
\label{sec:top}

\begin{figure}[t!]
\centering
\includegraphics[width=\columnwidth]{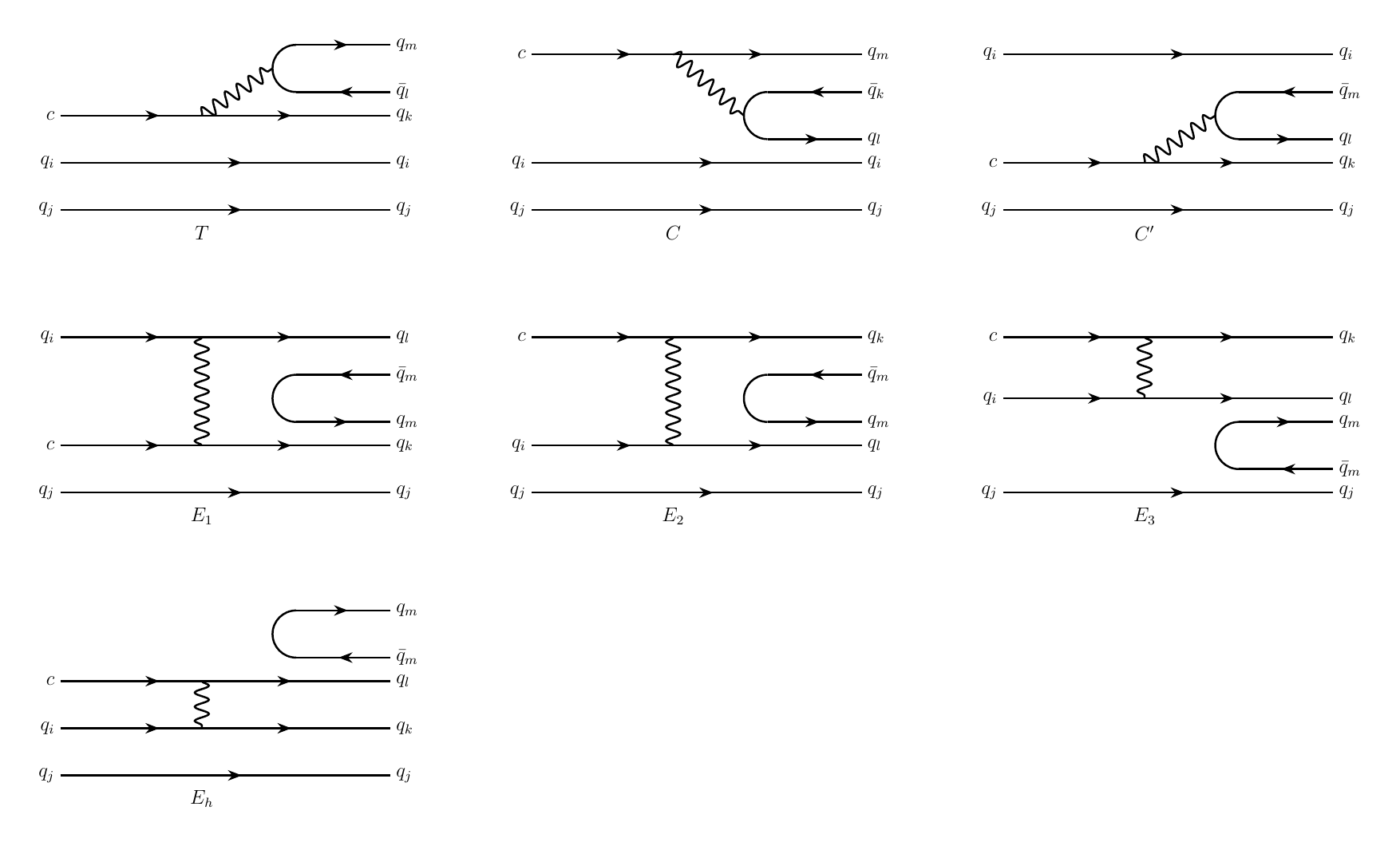}
\caption{Topological diagrams contributing to the decays of $\Bc \to \Bdec\, P$.}
\label{Fig:TopDiag}
\end{figure}

It is important to distinguish topological diagrams from Feynman diagrams:
in the former only the weak interactions are explicitly depicted, while the
effects of strong interactions are absorbed into the initial and final
hadronic states. Figure~\ref{Fig:TopDiag} shows the complete set of
topological diagrams. The general TDA amplitude can be written as
\begin{widetext}
\begin{equation}
\label{eq:TDAamp1}
\begin{aligned}
\mathcal{A}_{\rm TDA}=
& T(\mathcal{B}_c)^{i j} H_l^{k m}M^l_m \left[
  b_{1}  \left(\mathcal{B}_D\right)_{ijk}
+ b_{2} \left(\mathcal{B}_D\right)_{ikj}
+ b_{3} \left(\mathcal{B}_D\right)_{jki}
\right]\\
& +C(\mathcal{B}_c)^{i j} H_k^{m l}M^k_m\left[
  b_4 \left(\mathcal{B}_D\right)_{i j l}
+ b_{5} \left(\mathcal{B}_D\right)_{i l j}
+ b_{6} \left(\mathcal{B}_D\right)_{j l i}
\right]\\
&+ C'(\mathcal{B}_c)^{i j} H_m^{k l}M^m_i\left[
b_{7} \left(\mathcal{B}_D\right)_{klj}
+ b_{8} \left(\mathcal{B}_D\right)_{kjl}
+ b_{9} \left(\mathcal{B}_D\right)_{ljk}
\right]\\
&+E_{1}(\mathcal{B}_c)^{i j} H_i^{k l}M_l^m\left[
b_{10} \left(\mathcal{B}_D\right)_{jkm}
+ b_{11}  \left(\mathcal{B}_D\right)_{jmk}
+ b_{12}  \left(\mathcal{B}_D\right)_{kmj}
\right]\\
&+E_{2}(\mathcal{B}_c)^{i j} H_i^{k l}M_k^m\left[
b_{13} \left(\mathcal{B}_D\right)_{jlm}
+ b_{14} \left(\mathcal{B}_D\right)_{jml}
+ b_{15} \left(\mathcal{B}_D\right)_{lmj}
\right]\\
&+E_{3}(\mathcal{B}_c)^{i j} H_i^{k l}M_j^m\left[
b_{16} \left(\mathcal{B}_D\right)_{klm}
+ b_{17} \left(\mathcal{B}_D\right)_{kml}
+ b_{18} \left(\mathcal{B}_D\right)_{lmk}
\right] \\
&+E_{h}(\mathcal{B}_c)^{i j} H_i^{k l}M_m^m\left[
b_{19} \left(\mathcal{B}_D\right)_{jkl}
+ b_{20} \left(\mathcal{B}_D\right)_{jlk}
+ b_{21}  \left(\mathcal{B}_D\right)_{klj}
\right],
\end{aligned}
\end{equation}
\end{widetext}
where $(\mathcal{B}_c)^{ij}$, $M^i{}_j$, and the CKM-encoded tensor
coefficients are given by
\begin{equation}
\begin{split}
(\mathcal{B}_c)^{ij} &=
\begin{pmatrix}
0 & \Lambda_c^+ & \Xi_c^+ \\
-\Lambda_c^+ & 0 & \Xi_c^0 \\
-\Xi_c^+ & -\Xi_c^0 & 0
\end{pmatrix},\\
M^{i}_{j}&=\left(\begin{array}{ccc}
\frac{\pi^0+ \eta_{q}}{\sqrt{2}} & \pi^+ & K^+ \\
\pi^- & \frac{-\pi^0+ \eta_q}{\sqrt{2}} & K^0 \\
K^- & \overline{K}^0 & \eta_{s}
\end{array}\right),
\end{split}
\label{eq:tensors}
\end{equation}
with
\begin{equation}
\label{eq:eta81qs}
    \eta_{8}=\sqrt{\tfrac{1}{3}}\eta_{q}-\sqrt{\tfrac{2}{3}}\eta_{s},\qquad
    \eta_{1}=\sqrt{\tfrac{2}{3}}\eta_{q}+\sqrt{\tfrac{1}{3}}\eta_{s}.
\end{equation}
The physical states $\eta$ and $\eta'$ are given by
\begin{equation}
\begin{split}
\left(\begin{array}{c}
	\eta \\
	\eta'
\end{array}\right)&=\left(\begin{array}{cc}
	\cos \phi & -\sin \phi\\
	\sin \phi & \cos \phi
\end{array}\right)\left(\begin{array}{l}
	\eta_{q} \\
	\eta_{s}
\end{array}\right)\\
&=\left(\begin{array}{cc}
\cos \theta & -\sin \theta \\
\sin \theta & \cos \theta
\end{array}\right)\left(\begin{array}{c}
\eta_8 \\
\eta_1
\end{array}\right),
\end{split}
\label{eq:etamix}
\end{equation}
where the mixing angles $\theta$ and $\phi$ are related through
$\theta=\phi-\arctan\sqrt{2}$. 
Recent measurements of the mixing angle $\phi$ \cite{BESIII:2023ajr, BESIII:2023gbn, BESIII:2024njj}
yield $\phi=40^\circ$ within a few degrees, which corresponds to $\theta=-15^\circ$ (more precisely,  $-14.74^\circ$).
They are close to the theoretical expectation given in Ref. \cite{Feldmann:1998vh}.
The relevant Cabibbo--Kobayashi--Maskawa (CKM) matrix elements are
incorporated in the tensor coefficients
\begin{equation}
\begin{split}
&H_{2}^{31} = V^*_{cs}V_{ud}, \qquad
H_{3}^{31} = V^*_{cs}V_{us},\\
&H_{2}^{21} = V^*_{cd}V_{ud}, \qquad
H_{3}^{21} = V^*_{cd}V_{us}.
\end{split}
\label{eq:ckm}
\end{equation}
For the decuplet baryon we adopt the fully symmetric tensor notation of
Ref.~\cite{Wang:2024nxb}.

The 21 coefficients
$b_1,\dots,b_{21}$ in Eq.~\eqref{eq:TDAamp1} are not independent; they are
reduced in two steps.
The first step is kinematical. Each line of Eq.~\eqref{eq:TDAamp1} contains
three terms that differ only in the ordering of the indices of the decuplet
tensor, e.g.\ $(\mathcal{B}_D)_{klj}$, $(\mathcal{B}_D)_{kjl}$, and
$(\mathcal{B}_D)_{ljk}$ in the $C'$ line. Since the decuplet tensor is
totally symmetric, the three terms of each line are equal and can be
absorbed into the corresponding topological amplitude.
This reduces the 21 coefficients to 7.
The second step eliminates the external- and internal-$W$-emission
amplitudes $T$ and $C$. After the first step their contributions contain the
contractions $(\mathcal{B}_c)^{ij}(\mathcal{B}_D)_{ijk}$ and
$(\mathcal{B}_c)^{ij}(\mathcal{B}_D)_{ijl}$: the two flavor indices $(i,j)$
of the parent anti-triplet, antisymmetric under $i\leftrightarrow j$, are
contracted with two indices of the totally symmetric decuplet tensor. The
contraction of an antisymmetric tensor with a symmetric one vanishes
identically, so $T=C=0$. Physically, the two quarks inherited from the
color-antisymmetric light diquark of the parent baryon flow into the same
final-state baryon, whose flavor wave function is totally symmetric; the
antisymmetry of the parent anti-triplet under $i\leftrightarrow j$ is
therefore incompatible with the symmetry of the final-state baryon. In the
remaining five topologies the indices $(i,j)$ are never
contracted with two indices of the same symmetric tensor, so the
cancellation does not occur.

The amplitude therefore reduces to a linear combination of five topological
amplitudes, giving
\begin{equation}
\begin{aligned}
\mathcal{A} ={}& C'(\mathcal{B}_c)^{ij} H_m^{kl} (\mathcal{B}_D)_{klj} M_i^m\\
&+ E_{1}(\mathcal{B}_c)^{ij} H_i^{kl} (\mathcal{B}_D)_{jkm} M_l^m\\
&+ E_{2}(\mathcal{B}_c)^{ij} H_i^{kl} (\mathcal{B}_D)_{jlm} M_k^m\\
&+ E_{3}(\mathcal{B}_c)^{ij} H_i^{kl} (\mathcal{B}_D)_{klm} M_j^m\\
&+ E_{h}(\mathcal{B}_c)^{ij} H_i^{kl} (\mathcal{B}_D)_{klj} M_m^m.
\end{aligned}
\label{eq:TDAamp}
\end{equation}

In the exact $SU(3)_F$ limit a further reduction takes place, which
\emph{does} invoke the dynamical content of the KPW theorem. The theorem
states that the quark pair created at the weak vertex and absorbed by a
single hadron must be antisymmetric in
flavor~\cite{Korner:1970xq,Pati:1970fg}. In the $SU(3)$ decomposition of the
weak Hamiltonian this eliminates the flavor-symmetric $\mathbf{15}$
component 
so that $H_i{}^{kl}=-H_i{}^{lk}$. A Fierz rearrangement of the quark
fields---in the tensor language, the interchange of the two weak-quark
indices $k\leftrightarrow l$---then maps the $E_1$ structure onto minus the
$E_2$ structure, while $C'$, $E_3$, and $E_h$ are odd under this interchange
and therefore vanish. One is left with $C'=E_3=E_h=0$ and $E_2=-E_1$, i.e.\
a single independent amplitude. 

We stress that the reduction above is used here as the bookkeeping of the exact
$SU(3)_F$ limit rather than as an exact selection rule.
Reference~\cite{Wang:2026kpw} has argued that the valence-color argument does
not by itself establish one. Our strategy is therefore to take the relations
$C'=E_3=E_h=0$ and $E_2=-E_1$ at face value, fit them, and let the data decide
how badly they fail; the size of the failure then measures the $SU(3)_F$
breaking that the theorem would have to absorb.

These relations forbid ten of the 55 channels, including the $C'$-driven
$\Xi_c^+\to\Xi^{*0}\pi^+$ and $\Xi_c^+\to\Sigma^{*+}\bar K^0$. The present
data on these two modes, $<2.9\times10^{-3}$ and
$(29\pm20)\times10^{-3}$, are still compatible with zero, so they do not by
themselves establish $SU(3)_F$ breaking. The decisive evidence comes instead
from the decay asymmetries: a single amplitude predicts the same sign of
$\alpha$ for every channel, whereas the measurements exhibit both signs.
Quantitatively, imposing the KPW relations raises $\chi^2_{\min}$ from
$31.64$ (three degrees of freedom) to $436.2$ (ten degrees of freedom), with
$\Delta\chi^2=404.6$ for $\Delta(\mathrm{d.o.f.})=7$
(Sec.~\ref{subsec:su3fit}).


Equation~\eqref{eq:TDAamp} is nevertheless the form adopted in this work
for two reasons. First, it is the most general amplitude structure
consistent with the flavor tensors and remains valid beyond the exact
$SU(3)_F$ limit. Second,
the breaking effects are absorbed into the five
topological amplitudes themselves, so that no additional parameters or
new breaking-induced topologies are required, in contrast with
Ref.~\cite{Wang:2024nxb}, where linear $SU(3)_F$ breaking is implemented by
adding a breaking Hamiltonian proportional to $(m_s-m_d)\bar{s}s$, which
generates four extra $SU(3)_F$-breaking topologies. The global fit of
Sec.~\ref{sec:num} therefore doubles as a test of flavor $SU(3)$ symmetry.
The per-channel coefficients of $C',E_1,E_2,E_3,E_h$ are listed in
Tables~\ref{tab:CFamp}, \ref{tab:SCSamp}, and \ref{tab:DCSdecay} for the CF,
SCS, and DCS modes, respectively, with the common CKM factors factored out.
Each topological amplitude is parametrized by an independent real $P$-wave
and $D$-wave coefficient,
\begin{equation}
C = \sum_{i} a_i\, C_i 
\,,\qquad
D = \sum_{i} a_i\, D_i 
\,,
\label{eq:param}
\end{equation}
where $a_i$ are the channel-dependent coefficients given in
Tables~\ref{tab:CFamp}--\ref{tab:DCSdecay}, modulo CKM factors. This yields
10 real fit parameters $C_{C'},C_{E_1},C_{E_2},C_{E_3},C_{E_h}$ and
$D_{C'},D_{E_1},D_{E_2},D_{E_3},D_{E_h}$.

Before turning to the numerical analysis, we note a set of relations among
the reduced amplitudes (with the CKM factors stripped off) that follow from
the isospin and $U$-spin structure of Eqs.~\eqref{eq:TDAamp1} and
\eqref{eq:TDAamp}, for example
\begin{equation}
\begin{split}
&\A(\Lambda_c^+\to\Sigma^{*+}\pi^0)=\A(\Lambda_c^+\to\Sigma^{*0}\pi^+),\\
&\A(\Xi_c^+\to\Sigma^{*0}\pi^+)=-\A(\Lambda_c^+\to\Sigma^{*0}K^+),\\
&\A(\Xi_c^+\to\Xi^{*0}\pi^+)=-\A(\Xi_c^+\to\Sigma^{*+}\bar K^0),\\
&\A(\Lambda_c^+\to\Delta^{++}K^-)
 =\sqrt{3}\,\A(\Lambda_c^+\to\Delta^{+}\bar K^0),\\
&\A(\Lambda_c^+\to\Delta^{0}K^{+})=-\A(\Lambda_c^+\to\Delta^{+}K^{0}).
\end{split}
\label{eq:relations}
\end{equation}
The third relation ties the branching fractions of
$\Xi_c^+\to\Xi^{*0}\pi^+$ and $\Xi_c^+\to\Sigma^{*+}\bar K^0$ together; with
the present experimental uncertainties both modes are compatible with zero
(Sec.~\ref{sec:num}). The main surviving tension instead follows from the
fourth relation, which links the well-measured $\Lambda_c^+\to\Delta^{++}K^-$
to $\Xi_c^+\to\Delta^{++}K^-$ through the same $E_2$ topology.

\begin{table*}[t]
\centering
\caption{The expansions of Cabibbo-favored decay amplitudes, in which the
common CKM factor $V_{cs}V_{ud}$ has been ignored.}
\label{tab:CFamp}
\begin{tabular}{llll}
\toprule
Channel & ~~~~~~TDA & ~~ Channel & ~~~~~~TDA \\
\midrule
$\Lambda_c^+ \to \Delta^{++} K^{-}$&
$-E_{2}$&
$\Xi_c^0 \to \Xi^{*0} \pi^{0}$&
$\frac{1}{\sqrt{6}}(-C'+E_1)$
\\
$\Lambda_c^+ \to \Delta^{+} \overline{K}^{0}$&
$-\frac{1}{\sqrt{3}}E_{2}$&
$\Xi_c^0 \to \Xi^{*0} \eta_1$&
$\frac{1}{3}(C'+E_1+E_2+E_3+3E_h)$
\\
$\Lambda_c^+ \to \Sigma^{*+} \eta_1$&
$-\frac13(C'+E_1+E_{2}+E_3+3E_h)$&
$\Xi_c^0 \to \Xi^{*0} \eta_8$&
$\frac{1}{3\sqrt{2}}(C'+E_1-2E_2-2E_3)$
\\
$\Lambda_c^+ \to \Sigma^{*+} \eta_8$&
$-\frac{1}{3\sqrt{2}}(C'+E_1-2E_{2}+E_3)$
&
$\Xi_c^0 \to \Xi^{*-} \pi^+$&
$\frac{1}{\sqrt{3}}E_1$
\\
$\Lambda_c^+ \to \Sigma^{*+} \pi^0$&
$\frac{1}{\sqrt{6}}(C'-E_1-E_3)$
&
$\Xi_c^0 \to \Sigma^{*0} \overline{K}^0$&
$\frac{1}{\sqrt{6}}(-C'+E_2+E_3)$
\\
$\Lambda_c^+ \to \Sigma^{*0} \pi^+$&
$\frac{1}{\sqrt{6}}(C'-E_1-E_3)$
&
$\Xi_c^0 \to \Sigma^{*+} {K}^-$&
$\frac{1}{\sqrt{3}}(E_2+E_3)$
\\
$\Lambda_c^+ \to \Xi^{*0} K^+$&
$-\frac{1}{\sqrt{3}}(E_1+E_3)$
&
$\Xi_c^0 \to \Omega^{-} {K}^+$&
$E_1$\\
$\Xi_c^+ \to \Xi^{*0} \pi^+$&
$\frac{1}{\sqrt{3}}C'$
&
$\Xi_c^+ \to \Sigma^{*+} \overline{K}^0$&
$-\frac{1}{\sqrt{3}}C'$\\
\bottomrule
\end{tabular}
\end{table*}

\begin{table*}[t]
\centering
\caption{TDA amplitudes for singly Cabibbo-suppressed
$\Bc(\bar 3)\to \Bdec(10)P(8+1)$ decays in which the common CKM factor
$V_{cd}V_{ud}$ has been ignored.}
\label{tab:SCSamp}
\begin{tabular}{llll}
\toprule
Channel & ~~~~~~TDA
& ~~~Channel & ~~~~~~TDA  \\
\midrule
$\Lambda_c^+ \to \Delta^+ \pi^0$ &
$\frac{1}{\sqrt{6}}(C'-E_{1}+E_{2}-E_3)$&
$\Xi_c^+ \to \Sigma^{*+} \pi^0$ &
$\frac{1}{\sqrt{6}}(E_{1}+E_3)$
\\
$\Lambda_c^+ \to \Delta^+ \eta_1$ &
$-\frac{1}{3}(C'+E_{1}+E_{2}+E_3+3E_h)$&
$\Xi_c^+ \to \Sigma^{*+} \eta_1$ &
$\frac{1}{3}(C'+E_{1}+E_2+E_3+3E_h)$
\\
$\Lambda_c^+ \to \Delta^+ \eta_8$ &
$-\frac{1}{3\sqrt{2}}(C'+E_{1}+E_{2}+E_3)$&
$\Xi_c^+ \to \Sigma^{*+} \eta_8$ &
$\frac{1}{3\sqrt{2}}(-2C'+E_{1}-2E_2+E_3)$
\\
$\Lambda_c^+ \to \Sigma^{*+} K^0$ &
$\frac{1}{\sqrt{3}}(C'-E_{2})$&
$\Xi_c^+ \to \Delta^{+} \overline{K}^0$ &
$\frac{1}{\sqrt{3}}(-C'+E_2)$
\\
$\Lambda_c^+ \to \Sigma^{*0} K^+$ &
$-\frac{1}{\sqrt{6}}(C'+E_1+E_3)$&
$\Xi_c^+ \to \Delta^{++} {K}^-$ &
$E_2$\\
$\Lambda_c^+ \to \Delta^{0} \pi^+$ &
$\frac{1}{\sqrt{3}}(C'-E_1-E_3)$&
$\Xi_c^+ \to \Xi^{*0} K^+$ &
$\frac{1}{\sqrt{3}}(-C'+E_1+E_3)$
\\
$\Lambda_c^+ \to \Delta^{++} \pi^-$ &
$-E_2$&
$\Xi_c^+ \to \Sigma^{*0} \pi^+$ &
$\frac{1}{\sqrt{6}}(C'+E_1+E_3)$
\\
$\Xi_c^0 \to \Sigma^{*0} \pi^0$ &
$-\frac{1}{2\sqrt{3}}(C'-2E_1+E_2+E_3)$&
$\Xi_c^0 \to \Sigma^{*-} \pi^+$ &
$\frac{2}{\sqrt{3}}E_1$
\\
$\Xi_c^0 \to \Sigma^{*0} \eta_1$ &
$\frac{\sqrt{2}}{3}(C'+E_1+E_2+E_3+3E_h)$&
$\Xi_c^0 \to \Sigma^{*+} \pi^-$ &
$\frac{1}{\sqrt{3}}(E_2+E_3)$
\\
$\Xi_c^0 \to \Sigma^{*0} \eta_8$ &
$\frac{1}{6}(-C'+2E_1-E_2-E_3)$&
$\Xi_c^0 \to \Delta^0 \overline{K}^0$ &
$\frac{1}{\sqrt{3}}(-C'+E_2+E_3)$\\
$\Xi_c^0 \to \Xi^{*0} K^0$ &
$\frac{1}{\sqrt{3}}(-C'+E_2+E_3)$
&
$\Xi_c^0 \to \Delta^+ K^-$ &
$\frac{1}{\sqrt{3}}(E_2+E_3)$
\\
$\Xi_c^0 \to \Xi^{*-} K^+$ &
$\frac{2}{\sqrt{3}}E_1$ & & \\
\bottomrule
\end{tabular}
\end{table*}

\begin{table*}[t]
\centering
\caption{The expansions of doubly Cabibbo-suppressed decay amplitudes, in
which the common CKM factor $V_{cd}V_{us}$ has been ignored.}
\label{tab:DCSdecay}
\begin{tabular}{llll}
\toprule
Channel & ~~~~~~TDA & ~~~Channel & ~~~~~~TDA  \\
\midrule
$\Lambda_c^+ \to \Delta^0 K^{+}$&
$\frac{1}{\sqrt{3}}C'$&
$\Lambda_c^+ \to \Delta^+ K^{0}$
& $-\frac{1}{\sqrt{3}}C'$\\
$\Xi_c^+\to \Delta^{++} \pi^-$ & $-E_2$
&
$\Xi_c^0\to \Delta^{0} \pi^0$ &
$-\frac{1}{\sqrt{6}}(E_1-E_2-E_3)$
\\
$\Xi_c^+\to \Delta^{0} \pi^+$ &
$-\frac{1}{\sqrt{3}}(E_1+E_3)$
&
$\Xi_c^0\to \Delta^{0} \eta_1$ &
$-\frac{1}{3}(C'+E_1+E_2+E_3+3E_h)$
\\
$\Xi_c^+\to \Delta^{+} \pi^0$ &
$-\frac{1}{\sqrt{6}}(E_1-E_2+E_3)$
&
$\Xi_c^0\to \Delta^{0} \eta_8$ &
$\frac{1}{3\sqrt{2}}(2C'-E_1-E_2-E_3)$
\\
$\Xi_c^+\to \Delta^{+} \eta_1$ &
$-\frac{1}{3}(C'+E_1+E_2+E_3+3E_h)$
&
$\Xi_c^0\to \Sigma^{*0} K^0$ &
$\frac{1}{\sqrt{6}}(C'-E_2-E_3)$
\\
$\Xi_c^+\to \Delta^{+} \eta_8$ &
$\frac{1}{3\sqrt{2}}(2C'-E_1-E_2-E_3)$
&
$\Xi_c^0\to \Sigma^{*-} K^+$ &
$-\frac{1}{\sqrt{3}}E_1$
\\
$\Xi_c^+\to \Sigma^{*0} K^+$ &
$\frac{1}{\sqrt{6}}(C'-E_1-E_3)$
&
$\Xi_c^0\to \Delta^{-} \pi^+$ &
$-E_1$
\\
$\Xi_c^+\to \Sigma^{*+} K^0$ &
$-\frac{1}{\sqrt{3}}E_2$
&
$\Xi_c^0\to \Delta^{+} \pi^-$ &
$-\frac{1}{\sqrt{3}}(E_2+E_3)$
\\
\bottomrule
\end{tabular}
\end{table*}

It is instructive to compare the channel content of
Tables~\ref{tab:CFamp}--\ref{tab:DCSdecay} with the corresponding tables of
Ref.~\cite{Wang:2024nxb}, which uses the same five topologies. 
A channel-by-channel comparison shows complete agreement.
By keeping all five amplitudes free, we let these parameters be determined by
the data. In such a case, the ten modes whose amplitudes are forbidden by the KPW
theorem in the $SU(3)_F$ limit---the CF modes
$\Xi_c^+\to\Sigma^{*+}\bar K^0$ and $\Xi_c^+\to\Xi^{*0}\pi^+$, which are
proportional to $C'$, the SCS modes $\Lambda_c^+\to\Delta^+\eta$ and
$\Lambda_c^+\to\Delta^+\eta'$, and the DCS modes
$\Lambda_c^+\to\Delta^+K^0$, $\Lambda_c^+\to\Delta^0K^+$,
$\Xi_c^+\to\Delta^+\eta$, $\Xi_c^+\to\Delta^+\eta'$,
$\Xi_c^0\to\Delta^0\eta$, and $\Xi_c^0\to\Delta^0\eta'$, whose amplitudes
are proportional to $C'$ or involve $E_h$---acquire nonvanishing amplitudes in
the present fit. As discussed in Sec.~\ref{sec:num}, however, the present
data on the two CF modes are still compatible with zero; the main surviving
tension instead concerns $\Xi_c^+\to\Delta^{++}K^-$. For completeness we
recall that in the
$SU(3)_F$ analysis of Ref.~\cite{Geng:2025wfi} the $\eta'$ modes are not
tabulated, since the $\eta'$ meson is assumed to be dominated by the $SU(3)_F$
singlet and its contribution is neglected.

\section{Numerical analysis}
\label{sec:num}

\subsection{Experimental status}
\label{subsec:exp}

At present, 13 experimental measurements are available for
$\Bc\to\Bdec P$ decays, including branching fractions and decay asymmetries.
In 2024 the BESIII Collaboration measured the decay asymmetry of
$\Lambda_c^+\to\Sigma^{*+}\eta$ via the amplitude analysis of
$\Lambda_c^+\to\Lambda\pi^+\eta$ \cite{BESIII:2024mbf}. The branching
fraction of $\Xi_c^+\to\Sigma^{*+}\bar K^0$,
$\mathcal{B}=(29\pm20)\times10^{-3}$, is the largest measured one in the data
set. All available data, summarized in Table~\ref{tab:Exp}, are taken from
the PDG \cite{ParticleDataGroup:2026pmf} unless specified, and are used as
inputs for the global fit. The upper limit
$\mathcal{B}(\Xi_c^+\to\Xi^{*0}\pi^+)<2.9\times10^{-3}$ is implemented as a
one-sided constraint.

\begin{table}[t]
\centering
\caption{Experimental measurements of the branching fractions and the decay
asymmetry $\alpha$ in the decays of $\Bc \to \Bdec P$. The order of magnitude
of the branching fractions is $10^{-3}$. The data are taken from
Ref.~\cite{ParticleDataGroup:2026pmf} unless specified.}
\label{tab:Exp}
\begin{tabular}{ l c c }
\toprule
Mode & $\mathcal{B}$ & $\alpha$  \\
\midrule
$\Lambda^+_c \to \Delta^{++}K^- $   & $18.0\pm0.8$  & $0.55\pm 0.04$  \\
$\Lambda^+_c \to \Sigma^{* +}\pi^0$   & $5.1\pm 0.7$  & $-0.92\pm0.09$ \\
$\Lambda^+_c \to \Sigma^{* 0}\pi^+$   & $5.7\pm0.8$  & $-0.79\pm0.11$ \\
$\Lambda^+_c \to \Sigma^{* +}\eta$   &  $6.78\pm 0.76$
  & $-0.61\pm0.16$ \cite{BESIII:2024mbf} \\
$\Lambda^+_c \to \Xi^{* 0} K^+$   & $4.9\pm 0.6$  &  \\
\midrule
$\Xi^+_c \to \Sigma^{* +} \overline{K}^0$   & $29\pm 20$  &  \\
$\Xi^+_c \to \Xi^{* 0} \pi^+$   & $<2.9$  &  \\
$\Xi^+_c \to \Delta^{++} K^-$   & $1.1\pm 0.5$  &  \\
\midrule
$\Xi^0_c \to \Omega^{-} K^+$   & $4.2\pm 0.9$  &  \\
\bottomrule
\end{tabular}
\end{table}

\subsection{Fitting strategy}
\label{subsec:strategy}

The $\chi^2$ function is defined as
\begin{equation}
\chi^2 = \sum_i \frac{\big(\mathcal{B}^{\rm TDA}_i - \mathcal{B}^{\rm exp}_i\big)^2}{\Delta_i^2}
+ \sum_i \frac{\big(\alpha^{\rm TDA}_i - \alpha^{\rm exp}_i\big)^2}{\delta_i^2},
\label{eq:chi2}
\end{equation}
where $\mathcal{B}^{\rm TDA}$ and $\alpha^{\rm TDA}$ are calculated using
Eq.~\eqref{eq:obs}, with the amplitudes listed in
Tables~\ref{tab:CFamp}--\ref{tab:DCSdecay}. For the uncertainties of the
branching fractions ($\Delta$) and decay asymmetries ($\delta$), we assume
that the experimental errors dominate and are uncorrelated. The upper limit
$\mathcal{B}(\Xi_c^+\to\Xi^{*0}\pi^+)<2.9\times10^{-3}$ is implemented as the
one-sided constraint $\chi^2\to\chi^2+\max[0,(\mathcal{B}^{\rm TDA}-2.9)/2.9]^2$.
In total, 13 observables are included in the fit with 10 free parameters.

The minimization of Eq.~\eqref{eq:chi2} is performed with a multi-start
least-squares optimizer (300 random starting points, trust-region reflective
algorithm) to avoid local minima. All 300 starts reach the same minimum; the
ten lowest agree to within $10^{-13}$ in $\chi^2$, and at the minimum the
largest component of the gradient is
$|\partial\chi^2/\partial p_i|<3\times10^{-7}$ for $p_i$ in units of
$10^{-6}\,\mathrm{GeV}^{-1}$. The direction along which $\chi^2$ is exactly
flat is parametrized explicitly in Eq.~\eqref{eq:flat} below, so that the
solution is defined up to the corresponding one-parameter family rather than
by a covariance matrix, which is singular. A global sign flip of all ten amplitudes
leaves $\chi^2$ invariant; we fix the convention $C_{E_2}>0$. Because the
number of observables is barely larger than the number of parameters, several
directions of the parameter space are weakly constrained and the covariance
matrix is near-singular. We therefore quote \emph{profile-likelihood}
$1\sigma$ intervals, obtained by minimizing $\chi^2$ with respect to the
other nine parameters at a fixed value of the parameter under consideration
and scanning until $\chi^2-\chi^2_{\min}=1$.

The physical $\eta$ and $\eta'$ modes are obtained from the $\eta_8$ and
$\eta_1$ amplitudes of Tables~\ref{tab:CFamp}--\ref{tab:DCSdecay} with the
mixing angle $\theta=-15^\circ$ of Eq.~\eqref{eq:etamix}. The particle masses
used in the phase space are the PDG values \cite{ParticleDataGroup:2026pmf},
i.e., $m_{\Delta}=1.232$~GeV, $m_{\Sigma^*}=1.385$~GeV, $m_{\Xi^*}=1.53$~GeV,
$m_{\Omega}=1.672$~GeV, together with the charm-baryon masses
$m_{\Lambda_c}=2.2865$~GeV, $m_{\Xi_c^+}=2.4677$~GeV, and
$m_{\Xi_c^0}=2.4709$~GeV and the PDG meson masses.

\subsection{Fit results}
\label{subsec:num}

\subsubsection{Fit in the $SU(3)_F$ limit: the KPW relations imposed}
\label{subsec:su3fit}

Before presenting the general fit, we quantify how much of the fit quality
is due to $SU(3)_F$ breaking by imposing the $SU(3)_F$-limit relations of
the KPW theorem, $C'=E_3=E_h=0$ and $E_2=-E_1$, and fitting the single
independent amplitude $E_1$ alone. Since a topological amplitude is shared
by all channels, we allow its $P$-wave and $D$-wave parts to carry
independent phases, $C_{E_1}=\rho_C e^{i\theta_C}$ and
$D_{E_1}=\rho_D e^{i\theta_D}$; this corresponds to four real parameters,
of which one is unobservable---a common phase rotation of
$(C_{E_1},D_{E_1})$ leaves all observables invariant---so the fit
effectively contains three parameters, $(\rho_C,\rho_D,\Delta\theta)$ with
$\Delta\theta=\theta_D-\theta_C$ in the gauge $\theta_C=0$.

In this limit the amplitude of every channel factorizes,
$\mathcal{A}\propto(a_{E_1}-a_{E_2})E_1$, with $a_{E_1}$ and $a_{E_2}$ the
channel coefficients of Eq.~\eqref{eq:param}. Two consequences are
structural. First, the sign of the decay asymmetry,
$\operatorname{sign}\alpha=-\operatorname{sign}(\cos\Delta\theta)$, is the
same for all channels, whereas the data require
$\alpha(\Lambda_c^+\to\Delta^{++}K^-)>0$ but
$\alpha(\Lambda_c^+\to\Sigma^{*+}\pi^0)$,
$\alpha(\Lambda_c^+\to\Sigma^{*0}\pi^+)$, and
$\alpha(\Lambda_c^+\to\Sigma^{*+}\eta)<0$: the failure of the $SU(3)_F$
limit is qualitative, not merely quantitative. Second, the channels with
$a_{E_1}=a_{E_2}$---ten of the 55 modes, including the $C'$-driven
$\Xi_c^+\to\Sigma^{*+}\bar K^0$ and $\Xi_c^+\to\Xi^{*0}\pi^+$---vanish
identically; their present inputs, $(29\pm20)\times10^{-3}$ and
$<2.9\times10^{-3}$, are indeed consistent with zero.

The pattern is the same one that led Ref.~\cite{Wang:2026kpw} to challenge
the theorem. Besides a $6.3\sigma$ discrepancy in the octet channels
$\Xi_c^0\to pK^-$ and $\Lambda_c^+\to\Xi^0K^+$, those authors single out the
sign-sensitive tension between $\alpha(\Lambda_c^+\to\Delta^{++}K^-)$ and
$\alpha(\Lambda_c^+\to\Sigma^{*}\pi)$, which is precisely the qualitative
failure identified above. The present fit therefore reproduces, within an
independent framework, the conclusion reached there.

The multi-start fit, cross-checked against a dense scan of the
three-dimensional parameter space, gives $\chi^2_{\min}=436.2$ for
$13-3=10$ degrees of freedom, $\chi^2/\mathrm{d.o.f.}\simeq44$ (the minimum
is at $\rho_C=0.93$, $\rho_D=0.34$, in units of $10^{-6}\,\mathrm{GeV}^{-1}$); the four
$\alpha$ measurements alone contribute $327$ to $\chi^2_{\min}$.
Remarkably, the phase freedom is not used at all: the minimum sits exactly
at $\Delta\theta=180^\circ$, i.e. at real amplitudes with $C_{E_1}$ and
$D_{E_1}$ of opposite sign, and the $\chi^2$ is identical to that of the
two-parameter fit with real amplitudes. Relative to the general fit of
Eq.~\eqref{eq:chi2result} below, the KPW relations cost
$\Delta\chi^2=404.6$ for $\Delta(\mathrm{d.o.f.})=7$, corresponding to
$p\simeq2\times10^{-83}$: the data demand sizable $SU(3)_F$ breaking.

Table~\ref{tab:kpwcmp} lists the best-fit results of this KPW-respected fit
channel by channel, in the same format as Table~\ref{tab:cmp} for the general
fit. The pattern of the discrepancies is transparent. Since the KPW limit
fixes the sign of $\alpha$ to be common to all channels, the fit predicts
$\alpha>0$ for all four measured modes, against the signs $+,-,-,-$ of the
data; these four asymmetry measurements alone contribute $327$ to
$\chi^2_{\min}$, the individual pulls reaching $12\sigma$. Several branching
fractions are also systematically off, most notably
$\mathcal{B}(\Lambda_c^+\to\Xi^{*0}K^+)=1.4\times10^{-3}$ versus the measured
$4.9\times10^{-3}$ (pull $-5.8$), while
$\mathcal{B}(\Xi_c^+\to\Delta^{++}K^-)$ is overshot by $5.7\sigma$. The two
$C'$-driven modes have exactly vanishing amplitudes in this limit, which is
still compatible with their present experimental inputs. The failure of the
$SU(3)_F$ limit is therefore spread over many channels rather than being
driven by a single mode.

\begin{table*}[t]
\centering
\caption{Best-fit results of the KPW-respected ($SU(3)_F$-limit) fit compared
with the experimental inputs of Table~\ref{tab:Exp}. Branching fractions are
in units of $10^{-3}$, and the last two columns give the branching-fraction and asymmetry
pulls separately, following the convention of Table~\ref{tab:cmp}. The uncertainties of the predictions are the $1\sigma$
intervals obtained by propagating the three fit parameters via
Markov-chain Monte Carlo. The two $C'$-driven modes have exactly zero
amplitude in this limit, so no asymmetry is defined for them.}
\label{tab:kpwcmp}
\setlength{\tabcolsep}{4.0pt}
\begin{tabular*}{\textwidth}{@{\extracolsep{\fill}}lcccccc}
\toprule
Mode & $\B_{\rm KPW}$ & $\B_{\rm exp}$ & $\alpha_{\rm KPW}$ & $\alpha_{\rm exp}$ & Pull$_{\B}$ & Pull$_{\alpha}$ \\
\midrule
$\Lambda_c^+ \to \Delta^{++}\, K^-$ & $18.50\pm0.60$ & $18.00 \pm 0.80$ & $+0.194 \pm 0.032$ & $0.55 \pm 0.04$ & $+0.63$ & $-8.89$ \\
$\Lambda_c^+ \to \Sigma^{*+}\, \pi^0$ & $2.76\pm0.09$ & $5.10 \pm 0.70$ & $+0.177 \pm 0.029$ & $-0.92 \pm 0.09$ & $-3.34$ & $+12.19$ \\
$\Lambda_c^+ \to \Sigma^{*0}\, \pi^+$ & $2.76\pm0.09$ & $5.70 \pm 0.80$ & $+0.177 \pm 0.029$ & $-0.79 \pm 0.11$ & $-3.68$ & $+8.79$ \\
$\Lambda_c^+ \to \Sigma^{*+}\, \eta$ & $3.79\pm0.12$ & $6.78 \pm 0.76$ & $+0.144 \pm 0.024$ & $-0.61 \pm 0.16$ & $-3.93$ & $+4.71$ \\
$\Lambda_c^+ \to \Xi^{*0}\, K^+$ & $1.40\pm0.05$ & $4.90 \pm 0.60$ & $+0.109 \pm 0.019$ & -- & $-5.84$ & -- \\
$\Xi_c^+ \to \Sigma^{*+}\, \bar{K}^0$ & $0.00\pm0.00$ & $29.00 \pm 20.00$ & -- & -- & $-1.45$ & -- \\
$\Xi_c^+ \to \Delta^{++}\, K^-$ & $3.95\pm0.13$ & $1.10 \pm 0.50$ & $+0.220 \pm 0.037$ & -- & $+5.70$ & -- \\
$\Xi_c^0 \to \Omega^-\, K^+$ & $4.11\pm0.13$ & $4.20 \pm 0.90$ & $+0.110 \pm 0.019$ & -- & $-0.10$ & -- \\
$\Xi_c^+ \to \Xi^{*0}\, \pi^+$ & $0.00\pm0.00$ & $< 2.9$ & -- & -- & $+0.00$ & -- \\
\bottomrule
\end{tabular*}
\end{table*}

The limit also makes a sharp prediction for the $\eta'$ modes. The singlet
($\eta_1$) component of the amplitude vanishes identically, so that with the
mixing angle $\theta=-15^\circ$ of Eq.~\eqref{eq:etamix} the $\eta'$ and
$\eta$ rates of any channel are related by
$\mathcal{B}(\eta')/\mathcal{B}(\eta)=\tan^2\theta=0.072$. The general fit
departs from this pattern by factors of $4$ and $50$, respectively, giving
$\mathcal{B}(\Lambda_c^+\to\Delta^+\eta')/\mathcal{B}(\Lambda_c^+\to
\Delta^+\eta)\simeq0.31$ and
$\mathcal{B}(\Xi_c^+\to\Sigma^{*+}\eta')/\mathcal{B}(\Xi_c^+\to
\Sigma^{*+}\eta)\simeq3.7$ (Table~\ref{tab:predSCS}).

\subsubsection{General five-amplitude fit}
\label{subsec:genfit}

The best fit gives
\begin{equation}
\chi^2_{\min} = 31.64\,,\qquad
\frac{\chi^2_{\min}}{\mathrm{d.o.f.}} = 10.5\,,
\label{eq:chi2result}
\end{equation}
with $\mathrm{d.o.f.}=13-10=3$. Of this total, the nine branching fractions
contribute $30.50$, of which $25.5$ (i.e.\ $81\%$) comes from
$\Xi_c^+\to\Delta^{++}K^-$ alone (pull $5.05$); the four decay asymmetries
contribute $0.86$ and the one-sided upper limit $0.28$. The fitted parameters
are listed in Table~\ref{tab:params} in units of
$10^{-6}\,\mathrm{GeV}^{-1}$; this is the natural order of magnitude for an
amplitude of dimension $\mathrm{GeV}^{-1}$ that reproduces
$\Gamma=O(10^{-13})$ GeV, and it is unrelated to the units in which the
branching fractions are quoted.

\begin{table}[b]
\centering
\caption{Fitted TDA parameters in units of $10^{-6}\,\mathrm{GeV}^{-1}$, with
profile-likelihood $1\sigma$ intervals. The sign convention $C_{E_2}>0$ is
chosen.}
\label{tab:params}
\begin{tabular}{cccc}
\toprule
Parameter & Best fit & Parameter & Best fit \\
\midrule
$C_{C'}$ & $0.520\,^{+0.113}_{-0.184}$ & $D_{C'}$ & $0.468\,^{+1.698}_{-1.873}$ \\
$C_{E1}$ & $0.921\,^{+0.122}_{-1.682}$ & $D_{E1}$ & $-1.425\,^{+6.568}_{-0.000}$ \\
$C_{E2}$ & $0.853 \pm 0.020$ & $D_{E2}$ & $-0.943 \pm 0.078$ \\
$C_{E3}$ & $0.740\,^{+0.000}_{-0.224}$ & $D_{E3}$ & $4.590\,^{+4.551}_{-0.000}$ \\
$C_{Eh}$ & $1.703\,^{+0.471}_{-0.342}$ & $D_{Eh}$ & $-0.346\,^{+5.011}_{-4.579}$ \\
\bottomrule
\end{tabular}
\end{table}

Several features of Table~\ref{tab:params} deserve comment. The $P$-wave
parameter $C_{E_2}$ remains tightly constrained, $C_{E_2}=(0.853\pm0.020)
\times 10^{-6}\,\mathrm{GeV}^{-1}$, as it controls the well-measured modes
$\Lambda_c^+\to\Delta^{++}K^-$ and $\Xi_c^+\to\Delta^{++}K^-$. In contrast,
$D_{E_1}$ is essentially unconstrained in the downward direction, and
$C_{E_3}$ and $D_{E_3}$ are only bounded from one side; these parameters
enter the fit mainly through channels without experimental measurements.
Among the $D$-wave parameters, $D_{E_2}$ and $D_{E_h}$ are well determined
by the measured decay asymmetries, whereas $D_{C'}$ is now much more loosely
determined, because the $C'$-driven $\Xi_c^+$ modes cease to provide a sharp
constraint once the large uncertainty on
$\mathcal{B}(\Xi_c^+\to\Sigma^{*+}\bar K^0)$ is taken into account.

A comment on the sign convention is in order. The observables of
Eq.~\eqref{eq:obs} involve the amplitudes only through the bilinear
combinations $|C|^2$, $|D|^2$, and ${\rm Re}(C^*D)$, so the $\chi^2$
function of Eq.~\eqref{eq:chi2} is invariant under the simultaneous sign
reversal $C_i\to-C_i$, $D_i\to-D_i$ of all ten reduced amplitudes. The
choice $C_{E_2}>0$ in Table~\ref{tab:params} merely fixes this overall
sign. Imposing the opposite convention, $C_{E_2}<0$, simply mirrors the
solution,
$C_{C'}=-0.520$, $C_{E_1}=-0.921$, $C_{E_2}=-0.853$, $C_{E_3}=-0.740$,
$C_{E_h}=-1.703$, $D_{C'}=-0.468$, $D_{E_1}=+1.425$, $D_{E_2}=+0.943$,
$D_{E_3}=-4.590$, $D_{E_h}=+0.346$ (in units of $10^{-6}\,\mathrm{GeV}^{-1}$), with the
$1\sigma$ intervals of Table~\ref{tab:params} reflected correspondingly.
We have verified explicitly that the mirror fit yields the same
$\chi^2_{\min}=31.64$ and reproduces every branching fraction, decay
asymmetry, and pull---and hence the comparison with experiment in
Tables~\ref{tab:predCF}--\ref{tab:cmp} and
Tables~\ref{tab:gcmpCF}--\ref{tab:gengDCS}---identically to machine
precision. Since the relative signs among the five topologies, which carry
the physical content of the fit, are unchanged by this transformation, all
conclusions drawn below are independent of the sign convention.

Finally, a remark on the explicit-breaking scheme of
Ref.~\cite{Wang:2024nxb}, in which first-order $SU(3)_F$ breaking is
implemented through four additional topologies: the amplitude set then
contains $5+4=9$ topologies, i.e.\ 18 real parameters for the same 13
observables, and with $\mathrm{d.o.f.}=-5$ the fit saturates, so that a
comparison of $\chi^2$ between the two schemes is not meaningful. We
therefore claim only that the five-amplitude description is the more
economical one, being testable with three degrees of freedom, and not that it
is superior.

A second degeneracy, which is physical rather than a matter of convention,
is more consequential for the predictions. The $E_1$ and $E_3$ amplitudes
enter every measured observable only through the two sums $C_{E_1}+C_{E_3}$
and $D_{E_1}+D_{E_3}$---fixed by the $\Lambda_c^+\to\Sigma^{*}\pi$ and
$\Lambda_c^+\to\Xi^{*0}K^+$ modes---with the single exception of
$\mathcal{B}(\Xi_c^0\to\Omega^-K^+)$. Because the $\Omega^-$ is heavy,
$Q_-/Q_+\simeq0.023$ for this channel, so that it constrains $C_{E_1}$ and
$D_{E_1}$ only through the combination
$Q_+C_{E_1}^{2}+Q_-D_{E_1}^{2}$, and the individual values of $C_{E_1}$ and
$D_{E_1}$ remain undetermined. The best fit therefore belongs to a
one-parameter family of exactly degenerate solutions. The family is most
transparent in the pair of combinations that the measured observables
actually depend on,
\begin{equation}
\begin{aligned}
\hat C_{E_1}+\hat C_{E_3}&=1.661\,,\\
\hat D_{E_1}+\hat D_{E_3}&=3.165\,,
\end{aligned}
\label{eq:flat}
\end{equation}
together with the single constraint on the individual $\hat C_{E_1}$ and
$\hat D_{E_1}$ that follows from
$\mathcal{B}(\Xi_c^0\to\Omega^-K^+)$, $Q_+\hat C_{E_1}^{\,2}+Q_-\hat
D_{E_1}^{\,2}=15.16$; here $\hat C_i\equiv10^{6}C_i$ and
$\hat D_i\equiv10^{6}D_i$, i.e.\ the amplitudes are expressed in units of
$10^{-6}\,\mathrm{GeV}^{-1}$ as in Table~\ref{tab:params}. Along this family $\chi^2_{\min}$ and \emph{every}
measured observable are invariant while the remaining six parameters stay
fixed. The constraint on the individual amplitudes is a shallow ellipse:
$\hat C_{E_1}$ and $\hat D_{E_1}$ sweep the intervals $[-0.95,+0.95]$ and
$[-6.20,+6.20]$, respectively. The representative quoted in
Table~\ref{tab:params} sits at $\hat C_{E_1}=+0.921$,
$\hat D_{E_1}=-1.425$, so that $\hat C_{E_3}=1.661-\hat C_{E_1}=+0.740$ and
$\hat D_{E_3}=3.165-\hat D_{E_1}=+4.590$; a point with
$\hat D_{E_1}>0$ is reached by moving along the branch
$\hat D_{E_1}\to\hat D_{E_3}$, which is degenerate with it.

The agreement with the existing data---the pulls of Table~\ref{tab:cmp},
the fitted parameters of Table~\ref{tab:params}, and all measured
observables---is thus independent of the position along this family. The
degeneracy does, however, propagate into the predictions for the channels
that involve $E_1$ or $E_3$ and have not yet been measured; these are almost
exclusively $\Xi_c^0$ modes. Table~\ref{tab:degen} lists the value at the
best fit and the range spanned along the family for the most sensitive of
them. The spread is largest for the Cabibbo-favored mode
$\Xi_c^0\to\Sigma^{*+}K^-$, whose branching fraction ranges from $15$ to
$75\times10^{-3}$, and for $\Xi_c^0\to\Xi^{*0}\eta$
($0.8$--$9.7\times10^{-3}$); the corresponding decay asymmetries vary over a
comparable part of the interval $[-1,+1]$. Predictions that are insensitive
to $E_1$ and $E_3$---for instance the $\eta'$ modes
$\Xi_c^+\to\Sigma^{*+}\eta'$ and $\Xi_c^0\to\Sigma^{*0}\eta'$---are
stable along the family. Measuring the decay asymmetry of the
singly-occurring $E_1$ channel $\Xi_c^0\to\Omega^-K^+$, which is presently
known only through its branching fraction, would lift the degeneracy, as
would first-order $SU(3)_F$-breaking corrections that remove the accidental
relation between the $E_1$ and $E_3$ amplitudes.

\begin{table}[b]
\centering
\caption{Branching fractions in units of $10^{-3}$ (for all CKM classes) of
the unmeasured channels that are most sensitive to the one-parameter
degeneracy of Eq.~\eqref{eq:flat}. The middle column gives the value at the
best fit and the last column the range spanned along the degenerate family
described in the text. The decay asymmetries of these modes vary over a
comparably wide interval.}
\label{tab:degen}
\begin{tabular}{lcc}
\toprule
Mode & $\mathcal{B}_{\mathrm{fit}}$ & Range \\
\midrule
$\Xi_c^0 \to \Sigma^{*+}\, K^-$ & $19.6$ & $14.9$--$74.8$ \\
$\Xi_c^0 \to \Xi^{*0}\, \eta$ & $1.73$ & $0.794$--$9.66$ \\
$\Xi_c^0 \to \Xi^{*0}\, \pi^0$ & $0.937$ & $0.473$--$7.55$ \\
$\Xi_c^0 \to \Delta^+\, K^-$ & $1.89$ & $1.29$--$7.18$ \\
$\Xi_c^0 \to \Xi^{*-}\, \pi^+$ & $5.05$ & $4.72$--$11.0$ \\
$\Xi_c^0 \to \Sigma^{*+}\, \pi^-$ & $1.53$ & $1.10$--$5.79$ \\
$\Xi_c^0 \to \Delta^0\, \bar{K}^0$ & $1.05$ & $0.574$--$5.41$ \\
$\Xi_c^0 \to \Sigma^{*-}\, \pi^+$ & $1.72$ & $1.53$--$5.13$ \\
$\Xi_c^0 \to \Sigma^{*0}\, \pi^0$ & $0.413$ & $0.005$--$5.12$ \\
$\Xi_c^0 \to \Sigma^{*0}\, \eta$ & $0.769$ & $0.002$--$0.825$ \\
$\Xi_c^0 \to \Xi^{*0}\, K^0$ & $0.258$ & $0.190$--$1.48$ \\
\bottomrule
\end{tabular}
\end{table}

Table~\ref{tab:cmp} compares the fitted predictions with the experimental
inputs and lists the pulls. The $\Lambda_c^+$ sector is described well, with
all pulls satisfying $|\mathrm{pull}|\le1.8$. The $\Xi_c^+$ sector is now dominated by a
single tension:
\begin{itemize}
\item $\Xi_c^+\to\Delta^{++}K^-$: it shares the $E_2$ topology with the
well-measured $\Lambda_c^+\to\Delta^{++}K^-$, but belongs to the SCS class,
so that its rate carries an additional factor
$|V_{cd}V_{ud}|^2\simeq0.05\,|V_{cs}V_{ud}|^2$ with respect to the CF mode.
With this factor included the $SU(3)$ structure predicts
$\mathcal{B}(\Xi_c^+\to\Delta^{++}K^-)\simeq3.6\times10^{-3}$
versus the measured $(1.1\pm0.5)\times10^{-3}$ (pull $\simeq+5$). This single
channel accounts for about $80\%$ of $\chi^2_{\min}$.
\item $\Xi_c^+\to\Sigma^{*+}\bar K^0$ versus
$\Xi_c^+\to\Xi^{*0}\pi^+$: both modes are driven by the single $C'$
topology with opposite signs [see Eq.~\eqref{eq:relations}], and phase space
fixes the ratio $\mathcal{B}(\Xi^{*0}\pi^+)/\mathcal{B}(\Sigma^{*+}\bar K^0)
\simeq 0.92$; this relation remains satisfied by the fit. With the current
experimental input
$\mathcal{B}(\Xi_c^+\to\Sigma^{*+}\bar K^0)=(29\pm20)\times10^{-3}$, however,
the pair is \emph{no longer} in conflict with the data: the fit returns
$\mathcal{B}(\Xi_c^+\to\Sigma^{*+}\bar K^0)=4.9\times10^{-3}$ (pull $-1.2$)
and $\mathcal{B}(\Xi_c^+\to\Xi^{*0}\pi^+)=4.5\times10^{-3}$, only mildly
above the measured upper limit $2.9\times10^{-3}$ (one-sided pull $+0.5$).
\end{itemize}
The remaining $\Xi_c^+\to\Delta^{++}K^-$ tension is shared by other analyses
in the $SU(3)_F$ limit \cite{Wang:2024nxb,Geng:2025wfi} and indicates the
necessity of first-order $SU(3)_F$-breaking corrections, or of a relative
phase between the partial-wave amplitudes of the $E_2$ topology.

\begin{table*}[t]
\centering
\caption{Predictions of $\mathcal{B}$ (in $10^{-3}$), $\alpha$, and
$\gamma$ in Cabibbo-favored decays. The physical $\eta$ and $\eta'$ modes are
obtained from the $\eta_8,\eta_1$ amplitudes with $\theta=-15^\circ$. The
uncertainties are the $1\sigma$ intervals obtained by propagating the fitted
parameter uncertainties via Markov-chain Monte Carlo. Channels are grouped by
the parent charmed baryon. The two rows marked as kinematically forbidden,
$\Lambda_c^+\to\Sigma^{*+}\eta'$ and $\Xi_c^0\to\Xi^{*0}\eta'$, lie
below their own threshold.}
\label{tab:predCF}
\begin{tabular}{lccc}
\toprule
Mode & $10^{3}\mathcal{B}$ & $\alpha$ & $\gamma$ \\
\midrule
$\Lambda_c^+ \to \Delta^{++}\, K^-$ & $16.59\pm0.58$ & $+0.544\pm0.031$ & $+0.839\pm0.020$ \\
$\Lambda_c^+ \to \Delta^+\, \bar{K}^0$ & $5.49\pm0.19$ & $+0.543\pm0.031$ & $+0.840\pm0.020$ \\
$\Lambda_c^+ \to \Sigma^{*+}\, \pi^0$ & $5.43\pm0.39$ & $-0.864\pm0.053$ & $+0.504\pm0.100$ \\
$\Lambda_c^+ \to \Sigma^{*0}\, \pi^+$ & $5.41\pm0.39$ & $-0.863\pm0.053$ & $+0.504\pm0.100$ \\
$\Lambda_c^+ \to \Xi^{*0}\, K^+$ & $4.77\pm0.40$ & $-0.533\pm0.179$ & $+0.846\pm0.125$ \\
$\Lambda_c^+ \to \Sigma^{*+}\, \eta$ & $6.78\pm0.59$ & $-0.610\pm0.125$ & $+0.792\pm0.108$ \\
$\Lambda_c^+ \to \Sigma^{*+}\, \eta'$ & \multicolumn{3}{c}{kinematically forbidden} \\
\midrule
$\Xi_c^+ \to \Xi^{*0}\, \pi^+$ & $4.45\pm1.55$ & $-0.400\pm0.637$ & $+0.916\pm0.463$ \\
$\Xi_c^+ \to \Sigma^{*+}\, \bar{K}^0$ & $4.87\pm1.86$ & $-0.431\pm0.653$ & $+0.902\pm0.485$ \\
\midrule
$\Xi_c^0 \to \Xi^{*0}\, \pi^0$ & $0.94\pm2.76$ & $+0.996\pm0.691$ & $-0.094\pm0.684$ \\
$\Xi_c^0 \to \Xi^{*-}\, \pi^+$ & $5.05\pm2.80$ & $+0.637\pm0.689$ & $+0.771\pm0.691$ \\
$\Xi_c^0 \to \Sigma^{*0}\, \bar{K}^0$ & $5.06\pm0.37$ & $-0.880\pm0.051$ & $+0.475\pm0.103$ \\
$\Xi_c^0 \to \Sigma^{*+}\, K^-$ & $19.57\pm21.34$ & $-0.867\pm0.638$ & $+0.498\pm0.366$ \\
$\Xi_c^0 \to \Omega^-\, K^+$ & $4.20\pm0.89$ & $+0.447\pm0.704$ & $+0.894\pm0.710$ \\
$\Xi_c^0 \to \Xi^{*0}\, \eta$ & $1.73\pm3.54$ & $+0.996\pm0.700$ & $-0.093\pm0.699$ \\
$\Xi_c^0 \to \Xi^{*0}\, \eta'$ & \multicolumn{3}{c}{kinematically forbidden} \\
\bottomrule
\end{tabular}
\end{table*}

\begin{table*}[t]
\centering
\caption{Predictions of $\mathcal{B}$ (in $10^{-4}$), $\alpha$, and
$\gamma$ in singly Cabibbo-suppressed decays. Uncertainties as in
Table~\ref{tab:predCF}, and channels are grouped in the same way.}
\label{tab:predSCS}
\begin{tabular}{lccc}
\toprule
Mode & $10^{4}\mathcal{B}$ & $\alpha$ & $\gamma$ \\
\midrule
$\Lambda_c^+ \to \Delta^{++}\, \pi^-$ & $12.88\pm0.45$ & $+0.593\pm0.032$ & $+0.805\pm0.024$ \\
$\Lambda_c^+ \to \Delta^+\, \pi^0$ & $3.35\pm0.50$ & $-0.497\pm0.099$ & $-0.868\pm0.056$ \\
$\Lambda_c^+ \to \Delta^0\, \pi^+$ & $10.36\pm0.80$ & $-0.941\pm0.038$ & $+0.339\pm0.116$ \\
$\Lambda_c^+ \to \Sigma^{*+}\, K^0$ & $0.36\pm0.38$ & $+0.991\pm0.465$ & $+0.132\pm0.469$ \\
$\Lambda_c^+ \to \Sigma^{*0}\, K^+$ & $5.00\pm0.65$ & $-0.617\pm0.309$ & $+0.787\pm0.264$ \\
$\Lambda_c^+ \to \Delta^+\, \eta$ & $19.12\pm1.09$ & $-0.276\pm0.122$ & $+0.961\pm0.042$ \\
$\Lambda_c^+ \to \Delta^+\, \eta'$ & $5.91\pm1.15$ & $-0.039\pm0.065$ & $+0.999\pm0.003$ \\
\midrule
$\Xi_c^+ \to \Delta^{++}\, K^-$ & $36.26\pm1.27$ & $+0.612\pm0.033$ & $+0.791\pm0.025$ \\
$\Xi_c^+ \to \Delta^+\, \bar{K}^0$ & $4.44\pm5.63$ & $+0.965\pm0.478$ & $-0.261\pm0.540$ \\
$\Xi_c^+ \to \Sigma^{*+}\, \pi^0$ & $22.68\pm3.06$ & $-0.829\pm0.188$ & $+0.559\pm0.267$ \\
$\Xi_c^+ \to \Sigma^{*0}\, \pi^+$ & $37.00\pm7.03$ & $-0.764\pm0.327$ & $+0.645\pm0.357$ \\
$\Xi_c^+ \to \Xi^{*0}\, K^+$ & $7.96\pm0.58$ & $-0.775\pm0.062$ & $+0.632\pm0.082$ \\
$\Xi_c^+ \to \Sigma^{*+}\, \eta$ & $6.68\pm2.89$ & $-0.868\pm0.396$ & $+0.496\pm0.466$ \\
$\Xi_c^+ \to \Sigma^{*+}\, \eta'$ & $24.68\pm4.22$ & $-0.028\pm0.071$ & $+1.000\pm0.002$ \\
\midrule
$\Xi_c^0 \to \Delta^+\, K^-$ & $18.94\pm20.79$ & $-0.944\pm0.685$ & $+0.331\pm0.434$ \\
$\Xi_c^0 \to \Delta^0\, \bar{K}^0$ & $10.46\pm16.33$ & $-0.996\pm0.764$ & $+0.087\pm0.467$ \\
$\Xi_c^0 \to \Sigma^{*+}\, \pi^-$ & $15.27\pm16.63$ & $-0.908\pm0.662$ & $+0.419\pm0.400$ \\
$\Xi_c^0 \to \Sigma^{*0}\, \pi^0$ & $4.13\pm17.50$ & $-0.273\pm0.720$ & $-0.962\pm0.653$ \\
$\Xi_c^0 \to \Sigma^{*-}\, \pi^+$ & $17.20\pm14.77$ & $+0.728\pm0.673$ & $+0.685\pm0.674$ \\
$\Xi_c^0 \to \Xi^{*0}\, K^0$ & $2.58\pm4.55$ & $-0.880\pm0.664$ & $+0.476\pm0.330$ \\
$\Xi_c^0 \to \Xi^{*-}\, K^+$ & $6.23\pm2.38$ & $+0.569\pm0.698$ & $+0.823\pm0.701$ \\
$\Xi_c^0 \to \Sigma^{*0}\, \eta$ & $7.69\pm4.24$ & $+0.450\pm0.737$ & $+0.893\pm0.662$ \\
$\Xi_c^0 \to \Sigma^{*0}\, \eta'$ & $16.32\pm2.85$ & $-0.077\pm0.072$ & $+0.997\pm0.006$ \\
\bottomrule
\end{tabular}
\end{table*}

\begin{table*}[t]
\centering
\caption{Predictions of $\mathcal{B}$ (in $10^{-5}$), $\alpha$, and
$\gamma$ in doubly Cabibbo-suppressed decays. Uncertainties and grouping as in
Table~\ref{tab:predCF}.}
\label{tab:predDCS}
\begin{tabular}{lccc}
\toprule
Mode & $10^{5}\mathcal{B}$ & $\alpha$ & $\gamma$ \\
\midrule
$\Lambda_c^+ \to \Delta^0\, K^+$ & $0.55\pm0.23$ & $-0.455\pm0.665$ & $+0.891\pm0.501$ \\
$\Lambda_c^+ \to \Delta^+\, K^0$ & $0.55\pm0.22$ & $-0.454\pm0.664$ & $+0.891\pm0.500$ \\
\midrule
$\Xi_c^+ \to \Delta^{++}\, \pi^-$ & $26.11\pm0.92$ & $+0.647\pm0.033$ & $+0.762\pm0.028$ \\
$\Xi_c^+ \to \Delta^+\, \pi^0$ & $13.28\pm5.27$ & $-0.877\pm0.141$ & $-0.481\pm0.290$ \\
$\Xi_c^+ \to \Delta^0\, \pi^+$ & $40.73\pm7.38$ & $-0.904\pm0.172$ & $+0.428\pm0.309$ \\
$\Xi_c^+ \to \Sigma^{*+}\, K^0$ & $3.70\pm0.13$ & $+0.517\pm0.030$ & $+0.856\pm0.018$ \\
$\Xi_c^+ \to \Sigma^{*0}\, K^+$ & $4.19\pm0.30$ & $-0.880\pm0.051$ & $+0.475\pm0.103$ \\
$\Xi_c^+ \to \Delta^+\, \eta$ & $24.14\pm4.16$ & $-0.250\pm0.400$ & $+0.968\pm0.159$ \\
$\Xi_c^+ \to \Delta^+\, \eta'$ & $44.06\pm7.96$ & $-0.078\pm0.122$ & $+0.997\pm0.010$ \\
\midrule
$\Xi_c^0 \to \Delta^+\, \pi^-$ & $14.09\pm15.68$ & $-0.964\pm0.699$ & $+0.266\pm0.457$ \\
$\Xi_c^0 \to \Delta^0\, \pi^0$ & $5.81\pm17.85$ & $-0.687\pm0.777$ & $-0.727\pm0.606$ \\
$\Xi_c^0 \to \Delta^-\, \pi^+$ & $11.31\pm13.99$ & $+0.814\pm0.654$ & $+0.581\pm0.654$ \\
$\Xi_c^0 \to \Sigma^{*0}\, K^0$ & $1.42\pm2.31$ & $-0.959\pm0.725$ & $+0.282\pm0.406$ \\
$\Xi_c^0 \to \Sigma^{*-}\, K^+$ & $1.56\pm1.06$ & $+0.679\pm0.683$ & $+0.735\pm0.684$ \\
$\Xi_c^0 \to \Delta^0\, \eta$ & $8.06\pm1.39$ & $-0.251\pm0.401$ & $+0.968\pm0.159$ \\
$\Xi_c^0 \to \Delta^0\, \eta'$ & $14.89\pm2.69$ & $-0.079\pm0.123$ & $+0.997\pm0.010$ \\
\bottomrule
\end{tabular}
\end{table*}

\begin{table*}[t]
\centering
\caption{Comparison of the fitted predictions with the experimental inputs of
Table~\ref{tab:Exp}. Branching fractions in units of $10^{-3}$. For modes with
both measured $\B$ and $\alpha$, the last two columns give the pull of the
branching fraction and that of the asymmetry separately; a dash marks the
absence of a measurement, and the dagger marks the one-sided pull of the upper
limit. The quoted
uncertainties of the TDA predictions are the $1\sigma$ intervals obtained by
propagating the fitted parameter uncertainties via Markov-chain Monte Carlo.}
\label{tab:cmp}
\setlength{\tabcolsep}{4.0pt}
\begin{tabular*}{\textwidth}{@{\extracolsep{\fill}}lcccccc}
\toprule
Mode & $\B_{\rm TDA}$ & $\B_{\rm exp}$ & $\alpha_{\rm TDA}$ & $\alpha_{\rm exp}$ & Pull$_{\B}$ & Pull$_{\alpha}$ \\
\midrule
$\Lambda_c^+ \to \Delta^{++}\, K^-$ & $16.59\pm0.58$ & $18.00 \pm 0.80$ & $+0.54 \pm 0.03$ & $0.55 \pm 0.04$ & $-1.77$ & $-0.15$ \\
$\Lambda_c^+ \to \Sigma^{*+}\, \pi^0$ & $5.43\pm0.39$ & $5.10 \pm 0.70$ & $-0.86 \pm 0.05$ & $-0.92 \pm 0.09$ & $+0.47$ & $+0.62$ \\
$\Lambda_c^+ \to \Sigma^{*0}\, \pi^+$ & $5.41\pm0.39$ & $5.70 \pm 0.80$ & $-0.86 \pm 0.05$ & $-0.79 \pm 0.11$ & $-0.36$ & $-0.67$ \\
$\Lambda_c^+ \to \Sigma^{*+}\, \eta$ & $6.78\pm0.59$ & $6.78 \pm 0.76$ & $-0.61 \pm 0.12$ & $-0.61 \pm 0.16$ & $0.00$ & $0.00$ \\
$\Lambda_c^+ \to \Xi^{*0}\, K^+$ & $4.77\pm0.40$ & $4.90 \pm 0.60$ & $-0.53 \pm 0.18$ & -- & $-0.22$ & -- \\
$\Xi_c^+ \to \Sigma^{*+}\, \bar{K}^0$ & $4.87\pm1.86$ & $29.00 \pm 20.00$ & $-0.43 \pm 0.65$ & -- & $-1.21$ & -- \\
$\Xi_c^+ \to \Delta^{++}\, K^-$ & $3.63\pm0.13$ & $1.10 \pm 0.50$ & $+0.61 \pm 0.03$ & -- & $+5.05$ & -- \\
$\Xi_c^0 \to \Omega^-\, K^+$ & $4.20\pm0.89$ & $4.20 \pm 0.90$ & $+0.45 \pm 0.70$ & -- & $0.00$ & -- \\
$\Xi_c^+ \to \Xi^{*0}\, \pi^+$ & $4.45\pm1.55$ & $< 2.9$ & $-0.40 \pm 0.64$ & -- & $+0.53^{\dagger}$ & -- \\
\bottomrule
\end{tabular*}
\end{table*}

Beyond the comparison with experiment, it is instructive to confront our
predictions with those obtained by other theoretical approaches.
Tables~\ref{tab:gcmpCF}--\ref{tab:gcmpDCS} collect the branching fractions
(upper row for each mode) and, where available, the decay asymmetry
parameters $\alpha$ (lower row) obtained in this work, together with the
results of Geng \emph{et al.}~\cite{Geng:2025wfi}, who describe the
amplitudes in the $SU(3)_F$ flavor-symmetry approach and include the
released-energy dependence of the partial waves as $SU(3)_F$-breaking
corrections, and those of Hsiao \emph{et al.}~\cite{Hsiao:2020eqs}, who
employ the quark-diagram scheme in which only the nonfactorizable
$W$-exchange amplitudes $E_B$ and $E_M$ contribute; the latter provide
branching fractions only. In addition,
Tables~\ref{tab:gengCF}--\ref{tab:gengDCS} confront the complete set of
predicted observables $\mathcal{B}$, $\alpha$, and $\gamma$ with the
$SU(3)_F$ results of Ref.~\cite{Geng:2025wfi}; since Ref.~\cite{Geng:2025wfi}
defines $\gamma$ with the opposite sign, its values are shown after flipping
the sign to conform to our convention. The overall pattern is rather
consistent among the analyses: the $\Delta^{++}$ modes dominate the SCS
sector and the DCS branching fractions are confined below the $10^{-3}$
level, and the $\alpha$ values of the $\Lambda_c^+$ modes agree with
Ref.~\cite{Geng:2025wfi} within uncertainties, except for
$\alpha(\Lambda_c^+\to\Delta^{++}K^-)$, whose apparent sign discrepancy
traces back to the experimental input: the sign of the measured
$\alpha(\Lambda_c^+\to\Delta^{++}K^-)$ quoted in Ref.~\cite{Geng:2025wfi}
($-0.55\pm0.05$) is opposite to that quoted in Table~\ref{tab:Exp}
($+0.55\pm0.04$), while our fit follows the latter. The most prominent
difference concerns the $C'$-driven pair
$\Xi_c^+\to\Sigma^{*+}\bar K^0$ and $\Xi_c^+\to\Xi^{*0}\pi^+$: in both
Refs.~\cite{Geng:2025wfi,Hsiao:2020eqs} these two modes are predicted to
vanish, either because the corresponding $SU(3)_F$ overlap factor is zero or
because the $C'$ topology is forbidden by the K\"orner--Pati--Woo theorem,
whereas the measurement
$\B(\Xi_c^+\to\Sigma^{*+}\bar K^0)=(29\pm20)\times10^{-3}$ is presently the
largest measured branching fraction in the data set, but the large error
attached to it no longer discriminates among the approaches: in the TDA fit
developed here the $C'$ amplitude is only loosely constrained and the
predicted value of $\B(\Xi_c^+\to\Sigma^{*+}\bar K^0)$ is much smaller than
the central experimental value, yet remains compatible with it at the
$1\sigma$ level. Quantitatively, the TDA fit developed
here reproduces the measured $\Lambda_c^+$ branching fractions and decay
asymmetries more closely, since it accommodates the sizable $E_h$ amplitude
that is absent in the quark-diagram scheme of Ref.~\cite{Hsiao:2020eqs}.

\subsection{Predictions}
\label{subsec:pred}

Tables~\ref{tab:predCF}--\ref{tab:predDCS} list the fitted predictions of
$\mathcal{B}$ (in units of $10^{-3}$, $10^{-4}$, and $10^{-5}$ for the CF, SCS,
and DCS modes, respectively), $\alpha$, and $\gamma$ for all 55 channels,
including the physical $\eta$ and $\eta'$ modes obtained with
$\theta=-15^\circ$; the channels are grouped according to the parent charmed
baryon. As explained in Sec.~\ref{sec:kin}, $\beta$ vanishes identically in
the present fit with real amplitudes, and is therefore omitted from the
tables. The quoted uncertainties are the $1\sigma$ intervals obtained by
propagating the fitted parameter uncertainties via Markov-chain Monte Carlo
sampling of the likelihood.

Two of the 55 channels are, however, kinematically closed. Since
$m_{\Sigma^{*+}}+m_{\eta'}=2.343$~GeV exceeds $m_{\Lambda_c^+}=2.2865$~GeV,
the decay $\Lambda_c^+\to\Sigma^{*+}\eta'$ is forbidden, and for the same
reason $\Xi_c^0\to\Xi^{*0}\eta'$ is excluded because
$m_{\Xi^{*0}}+m_{\eta'}=2.488$~GeV $>m_{\Xi_c^0}=2.4709$~GeV. Both channels
are marked as kinematically forbidden in Tables~\ref{tab:predCF},
\ref{tab:gcmpCF}, and \ref{tab:gengCF}; the corresponding entries in
Tables~\ref{tab:CFamp}--\ref{tab:DCSdecay} are retained only because the
topological decomposition is defined in the $SU(3)_F$ limit, where flavor, and
not phase space, decides which channels are allowed. The vanishing of
$\mathcal{B}(\Lambda_c^+\to\Sigma^{*+}\eta')$ quoted in
Ref.~\cite{Hsiao:2020eqs} is a phase-space effect of the same origin, not a
dynamical suppression. The remaining 53 channels are all open; the one closest
to threshold is $\Lambda_c^+\to\Delta^+\eta'$, where
$m_{\Delta^+}+m_{\eta'}=2.190$~GeV leaves about $97$~MeV of phase space.

Several predictions are noteworthy:
\begin{itemize}
\item In the CF sector, $\Xi_c^0\to\Sigma^{*+}K^-$ is predicted to be large,
$\mathcal{B}=15$--$75\times10^{-3}$; the range reflects the parameter
degeneracy of Eq.~\eqref{eq:flat}. It can be confronted with experiment
in the near future.
\item Outside the CF sector the $\eta'$ modes are predicted to be large,
e.g. $\mathcal{B}(\Xi_c^+\to\Sigma^{*+}\eta')\simeq
2.5\times10^{-3}$ and $\mathcal{B}(\Xi_c^0\to\Sigma^{*0}\eta')\simeq
1.6\times10^{-3}$. This is driven by the constructive interference of the
$E_h$ amplitude with the other topologies in the $\eta_1$ direction, amplified
by the $\eta$--$\eta'$ mixing. These predictions constitute stringent tests
of the framework.
\item In the SCS sector, the largest non-$\eta'$ branching fractions are
$\mathcal{B}(\Xi_c^+\to\Sigma^{*0}\pi^+)\simeq 3.7\times10^{-3}$ and
$\mathcal{B}(\Xi_c^+\to\Delta^{++}K^-)\simeq 3.6\times10^{-3}$, and the decay
asymmetries of the measured $\Lambda_c^+$ modes are given in
Table~\ref{tab:predSCS}.
\item The DCS branching fractions of the non-$\eta'$ modes are all below
$5\times10^{-4}$, the largest being
$\mathcal{B}(\Xi_c^+\to\Delta^0\pi^+)\simeq 4.1\times10^{-4}$.
\end{itemize}

\section{Summary and conclusion}
\label{sec:sum}

In this work we have performed a global $\chi^2$ fit of the topological-diagram
parameters for the two-body nonleptonic charmed-baryon decays
$\Bc\to\Bdec P$ within the TDA. The main results are as follows.
\begin{enumerate}
\item The flavor-tensor structure leaves five topological amplitudes
$C',E_1,E_2,E_3,E_h$, each described by a real $P$-wave and a real $D$-wave
coefficient; the KPW theorem in the exact $SU(3)_F$ limit instead imposes
$C'=E_3=E_h=0$ and $E_2=-E_1$, leaving a single amplitude. Fitting the
resulting 10 parameters to the 13 available observables gives
$\chi^2_{\min}=31.64$ with $\mathrm{d.o.f.}=3$, i.e.\
$\chi^2_{\min}/\mathrm{d.o.f.}=10.5$. Besides the overall sign of the
amplitudes, a physical flat direction leaves one combination of $E_1$ and
$E_3$ undetermined (Sec.~\ref{sec:num}), so that a one-parameter family of
solutions with the same $\chi^2$ exists. Parameter uncertainties are
therefore quoted as profile-likelihood $1\sigma$ intervals, and predictions
along this direction are reported as ranges in Table~\ref{tab:degen}.
\item The one-amplitude $SU(3)_F$ limit is decisively excluded. Imposing the
KPW relations gives $\chi^2_{\min}=436.2$ for 10 degrees of freedom, to be
compared with $31.64$ for 3 degrees of freedom in the general fit, i.e.\
$\Delta\chi^2=404.6$ for $\Delta(\mathrm{d.o.f.})=7$. The failure is
qualitative: a single amplitude predicts the same sign of $\alpha$ for all
channels, whereas the data exhibit both signs. Consistently, the fit
prefers significantly non-zero $C'$ and $E_3$ and, at the best fit, $E_2$
has the same sign as $E_1$ rather than the opposite one. Within the TDA the
breaking is absorbed into the five topological amplitudes themselves,
without additional parameters, in contrast with Ref.~\cite{Wang:2024nxb}.
\item The $\Lambda_c^+$ sector is described well, with all pulls satisfying
$|\mathrm{pull}|\le1.8$, including the decay asymmetries measured by BESIII.
\item The $\Xi_c^+$ sector is dominated by a single tension: the
$SU(3)_F$ structure ties $\Xi_c^+\to\Delta^{++}K^-$ to the well-measured
$\Lambda_c^+\to\Delta^{++}K^-$ through the same $E_2$ topology, so that the
predicted $\mathcal{B}(\Xi_c^+\to\Delta^{++}K^-)\simeq3.6\times10^{-3}$
deviates from the measured $(1.1\pm0.5)\times10^{-3}$ by about $5\sigma$ and
accounts for about $80\%$ of $\chi^2_{\min}$. The $C'$-driven pair
$\Xi_c^+\to\Sigma^{*+}\bar K^0$ and $\Xi_c^+\to\Xi^{*0}\pi^+$, by contrast,
is consistent with the data: the fit gives $4.9\times10^{-3}$ and
$4.5\times10^{-3}$, to be compared with $(29\pm20)\times10^{-3}$ and the
upper limit $2.9\times10^{-3}$, respectively. Resolving the remaining
tension calls for first-order $SU(3)_F$-breaking corrections or a relative
phase between the partial-wave amplitudes of the $E_2$ topology.
\item The branching fractions and the Lee--Yang parameters $\alpha$ and
$\gamma$ of all 55 CF, SCS, and DCS channels are predicted ($\beta$ vanishes
for real amplitudes); their uncertainties are obtained by propagating the
fitted parameter uncertainties with Markov-chain Monte Carlo. Two of these
channels, $\Lambda_c^+\to\Sigma^{*+}\eta'$ and
$\Xi_c^0\to\Xi^{*0}\eta'$, lie below their own threshold and are therefore
unobservable. Owing to the degeneracy of Eq.~\eqref{eq:flat}, predictions for
the $\Xi_c^0$ modes involving $E_1$ or $E_3$ are quoted as ranges
(Table~\ref{tab:degen}); among the open channels, several sizable branching
fractions, such as $\Xi_c^0\to\Sigma^{*+}K^-$
($15$--$75\times10^{-3}$), $\Xi_c^+\to\Sigma^{*+}\eta'\simeq
2.5\times10^{-3}$, and $\Xi_c^0\to\Sigma^{*0}\eta'\simeq1.6\times10^{-3}$,
can be tested at BESIII, Belle~II, and LHCb.
\end{enumerate}

With the continuous accumulation of data from flavor experiments, more
measurements of $\Bc\to\Bdec P$ decays are expected in the near future. Of
particular importance are the decay asymmetry of $\Xi_c^0\to\Omega^-K^+$,
which would lift the $E_1$--$E_3$ degeneracy, and precision studies of
$\Xi_c^+\to\Delta^{++}K^-$, which would clarify the remaining tension and
the role of first-order $SU(3)_F$ breaking.

\begin{acknowledgments}
This research was supported in part by the National Natural Science
Foundation of China under Grant No. 12475095 and National Science and
Technology Council of R.O.C. 
under Grant No. 114-2112-M-001-039.
\end{acknowledgments}

\appendix
\section{Channel-by-channel comparison with other approaches}
\label{app:cmp}

In this appendix we collect the detailed comparison of our predictions with
the results of Geng \emph{et al.}~\cite{Geng:2025wfi} and Hsiao
\emph{et al.}~\cite{Hsiao:2020eqs} that is summarized in
Sec.~\ref{sec:num}. Tables~\ref{tab:gcmpCF}--\ref{tab:gcmpDCS} compare the
branching fractions (upper row) and the decay asymmetry parameters $\alpha$
(lower row) channel by channel, while
Tables~\ref{tab:gengCF}--\ref{tab:gengDCS} confront the complete set of
observables $\mathcal{B}$, $\alpha$, and $\gamma$ with the $SU(3)_F$ results
of Ref.~\cite{Geng:2025wfi}, with the sign of $\gamma$ flipped to conform to
our convention. The channel content follows
Tables~\ref{tab:CFamp}--\ref{tab:DCSdecay}, restricted to the modes for which
predictions are available in the corresponding reference; a dash marks the
absence of such a prediction.

\begin{table*}[p]
\centering
\renewcommand{\arraystretch}{0.94}
\caption{Comparison of the branching fractions (in units of $10^{-3}$, upper
row for each mode) and decay asymmetry parameters $\alpha$ (lower row)
predicted in this work with those of Geng \emph{et al.}~\cite{Geng:2025wfi}
($SU(3)_F$ approach with $SU(3)_F$-breaking corrections) and Hsiao
\emph{et al.}~\cite{Hsiao:2020eqs} (quark-diagram scheme). The quoted
uncertainties of this work are the $1\sigma$ intervals obtained by
propagating the fitted parameter uncertainties via Markov-chain Monte Carlo.
The last column lists the experimental values of Table~\ref{tab:Exp}. A
dash means that no prediction or measurement is available in the
corresponding reference.}
\label{tab:gcmpCF}
\setlength{\tabcolsep}{3.0pt}
\scriptsize
\begin{tabular}{lcccc}
\toprule
Mode & This work & Geng \emph{et al.}~\cite{Geng:2025wfi} &
Hsiao \emph{et al.}~\cite{Hsiao:2020eqs} & Experiment \\
\midrule
\multirow{2}{*}{$\Lambda_c^+ \to \Delta^{++}\, K^-$} & $16.59\pm0.58$ & $19.74\pm0.92$ & $11.7\pm2.3$ & $18.0\pm0.8$ \\
 & $+0.544\pm0.031$ & $-0.54\pm0.04$ & -- & $0.55\pm0.04$ \\
\multirow{2}{*}{$\Lambda_c^+ \to \Delta^+\, \bar{K}^0$} & $5.49\pm0.19$ & $6.43\pm0.31$ & $3.9\pm0.8$ & -- \\
 & $+0.543\pm0.031$ & $-0.51\pm0.04$ & -- & -- \\
\multirow{2}{*}{$\Lambda_c^+ \to \Sigma^{*+}\, \pi^0$} & $5.43\pm0.39$ & $6.09\pm0.52$ & $2.8\pm0.4$ & $5.1\pm0.7$ \\
 & $-0.864\pm0.053$ & $-0.95\pm0.03$ & -- & $-0.92\pm0.09$ \\
\multirow{2}{*}{$\Lambda_c^+ \to \Sigma^{*0}\, \pi^+$} & $5.41\pm0.39$ & $5.99\pm0.51$ & $2.8\pm0.4$ & $5.7\pm0.8$ \\
 & $-0.863\pm0.053$ & $-0.94\pm0.03$ & -- & $-0.79\pm0.11$ \\
\multirow{2}{*}{$\Lambda_c^+ \to \Sigma^{*+}\, \eta$} & $6.78\pm0.59$ & $7.00\pm0.55$ & $7.3\pm1.5$ & $6.78\pm0.76$ \\
 & $-0.610\pm0.125$ & $0.52\pm0.17$ & -- & $-0.61\pm0.16$ \\
$\Lambda_c^+ \to \Sigma^{*+}\, \eta'$ & \multicolumn{3}{c}{kinematically forbidden} & -- \\
\multirow{2}{*}{$\Lambda_c^+ \to \Xi^{*0}\, K^+$} & $4.77\pm0.40$ & $5.02\pm0.63$ & $3.9\pm0.6$ & $4.9\pm0.6$ \\
 & $-0.533\pm0.179$ & $0.89\pm0.11$ & -- & -- \\
\multirow{2}{*}{$\Xi_c^0 \to \Sigma^{*+}\, K^-$} & $19.57\pm21.34$ & $5.43\pm0.25$ & $1.7\pm0.3$ & -- \\
 & $-0.867\pm0.638$ & $-0.65\pm0.03$ & -- & -- \\
\multirow{2}{*}{$\Xi_c^0 \to \Sigma^{*0}\, \bar{K}^0$} & $5.06\pm0.37$ & $2.68\pm0.12$ & $0.9\pm0.2$ & -- \\
 & $-0.880\pm0.051$ & $-0.63\pm0.03$ & -- & -- \\
\multirow{2}{*}{$\Xi_c^0 \to \Xi^{*0}\, \pi^0$} & $0.94\pm2.76$ & $5.08\pm0.49$ & $1.3\pm0.2$ & -- \\
 & $+0.996\pm0.691$ & $-0.97\pm0.03$ & -- & -- \\
\multirow{2}{*}{$\Xi_c^0 \to \Xi^{*0}\, \eta$} & $1.73\pm3.54$ & $5.35\pm0.38$ & $3.4\pm0.7$ & -- \\
 & $+0.996\pm0.700$ & $0.33\pm0.16$ & -- & -- \\
$\Xi_c^0 \to \Xi^{*0}\, \eta'$ & \multicolumn{3}{c}{kinematically forbidden} & -- \\
\multirow{2}{*}{$\Xi_c^0 \to \Xi^{*-}\, \pi^+$} & $5.05\pm2.80$ & $9.94\pm0.94$ & $2.5\pm0.4$ & -- \\
 & $+0.637\pm0.689$ & $-0.96\pm0.03$ & -- & -- \\
\multirow{2}{*}{$\Xi_c^0 \to \Omega^-\, K^+$} & $4.20\pm0.89$ & $10.78\pm1.06$ & $4.8\pm0.7$ & $4.2\pm0.9$ \\
 & $+0.447\pm0.704$ & $0.75\pm0.16$ & -- & -- \\
\multirow{2}{*}{$\Xi_c^+ \to \Sigma^{*+}\, \bar{K}^0$} & $4.87\pm1.86$ & -- & -- & $29\pm20$ \\
 & $-0.431\pm0.653$ & -- & -- & -- \\
\multirow{2}{*}{$\Xi_c^+ \to \Xi^{*0}\, \pi^+$} & $4.45\pm1.55$ & -- & -- & $<2.9$ \\
 & $-0.400\pm0.637$ & -- & -- & -- \\
\bottomrule
\end{tabular}
\end{table*}

\begin{table*}[p]
\centering
\renewcommand{\arraystretch}{0.94}
\caption{Same as Table~\ref{tab:gcmpCF}, for singly Cabibbo-suppressed
decays. The branching fractions are given in units of $10^{-4}$.}
\label{tab:gcmpSCS}
\setlength{\tabcolsep}{3.0pt}
\scriptsize
\begin{tabular}{lcccc}
\toprule
Mode & This work & Geng \emph{et al.}~\cite{Geng:2025wfi} &
Hsiao \emph{et al.}~\cite{Hsiao:2020eqs} & Experiment \\
\midrule
\multirow{2}{*}{$\Lambda_c^+ \to \Delta^{++}\, \pi^-$} & $12.88\pm0.45$ & $29.4\pm3.8$ & $7.0\pm1.4$ & -- \\
 & $+0.593\pm0.032$ & $-0.99\pm0.01$ & -- & -- \\
\multirow{2}{*}{$\Lambda_c^+ \to \Delta^+\, \pi^0$} & $3.35\pm0.50$ & $19.6\pm2.5$ & $5.6\pm1.1$ & -- \\
 & $-0.497\pm0.099$ & $-0.99\pm0.01$ & -- & -- \\
\multirow{2}{*}{$\Lambda_c^+ \to \Delta^0\, \pi^+$} & $10.36\pm0.80$ & $9.8\pm1.3$ & $3.3\pm0.5$ & -- \\
 & $-0.941\pm0.038$ & $-0.99\pm0.01$ & -- & -- \\
\multirow{2}{*}{$\Lambda_c^+ \to \Sigma^{*+}\, K^0$} & $0.36\pm0.38$ & $2.6\pm0.2$ & $3.5\pm0.7$ & -- \\
 & $+0.991\pm0.465$ & $0.24\pm0.15$ & -- & -- \\
\multirow{2}{*}{$\Lambda_c^+ \to \Sigma^{*0}\, K^+$} & $5.00\pm0.65$ & $1.3\pm0.1$ & $1.3\pm0.2$ & -- \\
 & $-0.617\pm0.309$ & $0.22\pm0.15$ & -- & -- \\
\multirow{2}{*}{$\Xi_c^+ \to \Delta^{++}\, K^-$} & $36.26\pm1.27$ & $40.6\pm3.2$ & $13.5\pm2.7$ & $11\pm5$ \\
 & $+0.612\pm0.033$ & $-0.92\pm0.03$ & -- & -- \\
\multirow{2}{*}{$\Xi_c^+ \to \Delta^+\, \bar{K}^0$} & $4.44\pm5.63$ & $13.2\pm1.0$ & $4.5\pm0.9$ & -- \\
 & $+0.965\pm0.478$ & $-0.92\pm0.04$ & -- & -- \\
\multirow{2}{*}{$\Xi_c^+ \to \Sigma^{*+}\, \pi^0$} & $22.68\pm3.06$ & $12.0\pm1.6$ & $3.2\pm0.5$ & -- \\
 & $-0.829\pm0.188$ & $-0.99\pm0.01$ & -- & -- \\
\multirow{2}{*}{$\Xi_c^+ \to \Sigma^{*0}\, \pi^+$} & $37.00\pm7.03$ & $11.0\pm0.6$ & $3.2\pm0.5$ & -- \\
 & $-0.764\pm0.327$ & $-0.44\pm0.04$ & -- & -- \\
\multirow{2}{*}{$\Xi_c^+ \to \Sigma^{*+}\, \eta$} & $6.68\pm2.89$ & $11.9\pm1.6$ & $9.1\pm1.8$ & -- \\
 & $-0.868\pm0.396$ & $-0.99\pm0.01$ & -- & -- \\
\multirow{2}{*}{$\Xi_c^+ \to \Xi^{*0}\, K^+$} & $7.96\pm0.58$ & $6.0\pm0.4$ & $5.0\pm0.8$ & -- \\
 & $-0.775\pm0.062$ & $0.03\pm0.12$ & -- & -- \\
\multirow{2}{*}{$\Xi_c^0 \to \Delta^+\, K^-$} & $18.94\pm20.79$ & $4.51\pm0.35$ & $1.0\pm0.2$ & -- \\
 & $-0.944\pm0.685$ & $-0.92\pm0.03$ & -- & -- \\
\multirow{2}{*}{$\Xi_c^0 \to \Delta^0\, \bar{K}^0$} & $10.46\pm16.33$ & $4.51\pm0.35$ & $1.0\pm0.2$ & -- \\
 & $-0.996\pm0.764$ & $-0.92\pm0.03$ & -- & -- \\
\multirow{2}{*}{$\Xi_c^0 \to \Sigma^{*-}\, \pi^+$} & $17.20\pm14.77$ & $8.04\pm1.09$ & $5.8\pm0.9$ & -- \\
 & $+0.728\pm0.673$ & $-0.99\pm0.01$ & -- & -- \\
\multirow{2}{*}{$\Xi_c^0 \to \Sigma^{*+}\, \pi^-$} & $15.27\pm16.63$ & $8.11\pm1.11$ & $1.0\pm0.2$ & -- \\
 & $-0.908\pm0.662$ & $-0.99\pm0.01$ & -- & -- \\
\multirow{2}{*}{$\Xi_c^0 \to \Sigma^{*0}\, \pi^0$} & $4.13\pm17.50$ & $0.83\pm0.04$ & $2.9\pm0.5$ & -- \\
 & $-0.273\pm0.720$ & $-0.45\pm0.04$ & -- & -- \\
\multirow{2}{*}{$\Xi_c^0 \to \Sigma^{*0}\, \eta$} & $7.69\pm4.24$ & $31.78\pm4.28$ & $1.2\pm0.3$ & -- \\
 & $+0.450\pm0.737$ & $-0.99\pm0.01$ & -- & -- \\
\multirow{2}{*}{$\Xi_c^0 \to \Xi^{*0}\, K^0$} & $2.58\pm4.55$ & $2.01\pm0.13$ & $1.6\pm0.4$ & -- \\
 & $-0.880\pm0.664$ & $0.04\pm0.12$ & -- & -- \\
\multirow{2}{*}{$\Xi_c^0 \to \Xi^{*-}\, K^+$} & $6.23\pm2.38$ & $8.05\pm0.52$ & $4.6\pm0.7$ & -- \\
 & $+0.569\pm0.698$ & $0.03\pm0.12$ & -- & -- \\
\bottomrule
\end{tabular}
\end{table*}

\begin{table*}[p]
\centering
\renewcommand{\arraystretch}{0.94}
\caption{Same as Table~\ref{tab:gcmpCF}, for doubly Cabibbo-suppressed
decays. The branching fractions are given in units of $10^{-5}$.}
\label{tab:gcmpDCS}
\setlength{\tabcolsep}{3.0pt}
\scriptsize
\begin{tabular}{lcccc}
\toprule
Mode & This work & Geng \emph{et al.}~\cite{Geng:2025wfi} &
Hsiao \emph{et al.}~\cite{Hsiao:2020eqs} & Experiment \\
\midrule
\multirow{2}{*}{$\Lambda_c^+ \to \Delta^0\, K^+$} & $0.55\pm0.23$ & -- & $0$ & -- \\
 & $-0.455\pm0.665$ & -- & -- & -- \\
\multirow{2}{*}{$\Lambda_c^+ \to \Delta^+\, K^0$} & $0.55\pm0.22$ & -- & $0$ & -- \\
 & $-0.454\pm0.664$ & -- & -- & -- \\
\midrule
\multirow{2}{*}{$\Xi_c^+ \to \Delta^{++}\, \pi^-$} & $26.11\pm0.92$ & $5.48\pm0.90$ & $7.8\pm1.6$ & -- \\
 & $+0.647\pm0.033$ & $-0.98\pm0.02$ & -- & -- \\
\multirow{2}{*}{$\Xi_c^+ \to \Delta^+\, \pi^0$} & $13.28\pm5.27$ & $3.66\pm0.60$ & $6.3\pm1.2$ & -- \\
 & $-0.877\pm0.141$ & $-0.98\pm0.02$ & -- & -- \\
\multirow{2}{*}{$\Xi_c^+ \to \Delta^0\, \pi^+$} & $40.73\pm7.38$ & $1.82\pm0.30$ & $3.7\pm0.7$ & -- \\
 & $-0.904\pm0.172$ & $-0.98\pm0.02$ & -- & -- \\
\multirow{2}{*}{$\Xi_c^+ \to \Sigma^{*+}\, K^0$} & $3.70\pm0.13$ & $0.45\pm0.02$ & $4.2\pm0.8$ & -- \\
 & $+0.517\pm0.030$ & $-0.62\pm0.03$ & -- & -- \\
\multirow{2}{*}{$\Xi_c^+ \to \Sigma^{*0}\, K^+$} & $4.19\pm0.30$ & $0.27\pm0.01$ & $1.5\pm0.2$ & -- \\
 & $-0.880\pm0.051$ & $-0.63\pm0.03$ & -- & -- \\
\multirow{2}{*}{$\Xi_c^0 \to \Delta^+\, \pi^-$} & $14.09\pm15.68$ & $6.11\pm1.01$ & $0.6\pm0.1$ & -- \\
 & $-0.964\pm0.699$ & $-0.98\pm0.02$ & -- & -- \\
\multirow{2}{*}{$\Xi_c^0 \to \Delta^0\, \pi^0$} & $5.81\pm17.85$ & $12.44\pm2.07$ & $1.4\pm0.3$ & -- \\
 & $-0.687\pm0.777$ & $-0.98\pm0.02$ & -- & -- \\
\multirow{2}{*}{$\Xi_c^0 \to \Delta^-\, \pi^+$} & $11.31\pm13.99$ & $18.44\pm3.05$ & $2.5\pm0.4$ & -- \\
 & $+0.814\pm0.654$ & $-0.98\pm0.02$ & -- & -- \\
\multirow{2}{*}{$\Xi_c^0 \to \Sigma^{*0}\, K^0$} & $1.42\pm2.31$ & $0.76\pm0.03$ & $0.5\pm0.1$ & -- \\
 & $-0.959\pm0.725$ & $-0.63\pm0.03$ & -- & -- \\
\multirow{2}{*}{$\Xi_c^0 \to \Sigma^{*-}\, K^+$} & $1.56\pm1.06$ & $1.52\pm0.07$ & $0.7\pm0.1$ & -- \\
 & $+0.679\pm0.683$ & $-0.63\pm0.03$ & -- & -- \\
\bottomrule
\end{tabular}
\end{table*}

\begin{table*}[p]
\centering
\renewcommand{\arraystretch}{0.94}
\caption{Comparison of the full set of predicted observables
($\mathcal{B}$ in $10^{-3}$, $\alpha$, and $\gamma$) with the $SU(3)_F$
results of Geng \emph{et al.}~\cite{Geng:2025wfi}. For each entry the upper
(lower) number is from this work (Ref.~\cite{Geng:2025wfi}); the sign of
$\gamma$ in Ref.~\cite{Geng:2025wfi} has been flipped to match our
convention. A dash means that no prediction is given in
Ref.~\cite{Geng:2025wfi}.}
\label{tab:gengCF}
\setlength{\tabcolsep}{3.5pt}
\scriptsize
\begin{tabular}{lccc}
\toprule
Mode & $\mathcal{B}$ & $\alpha$ & $\gamma$\textsuperscript{a} \\
\midrule
$\Lambda_c^+ \to \Delta^{++}\, K^-$ & \makecell{$16.59\pm0.58$\\ $19.74\pm0.92$} & \makecell{$+0.544\pm0.031$\\ $-0.54\pm0.04$} & \makecell{$+0.839\pm0.020$\\ $-0.82\pm0.03$} \\
$\Lambda_c^+ \to \Delta^+\, \bar{K}^0$ & \makecell{$5.49\pm0.19$\\ $6.43\pm0.31$} & \makecell{$+0.543\pm0.031$\\ $-0.51\pm0.04$} & \makecell{$+0.840\pm0.020$\\ $-0.83\pm0.03$} \\
$\Lambda_c^+ \to \Sigma^{*+}\, \pi^0$ & \makecell{$5.43\pm0.39$\\ $6.09\pm0.52$} & \makecell{$-0.864\pm0.053$\\ $-0.95\pm0.03$} & \makecell{$+0.504\pm0.100$\\ $-0.60\pm0.08$} \\
$\Lambda_c^+ \to \Sigma^{*0}\, \pi^+$ & \makecell{$5.41\pm0.39$\\ $5.99\pm0.51$} & \makecell{$-0.863\pm0.053$\\ $-0.94\pm0.03$} & \makecell{$+0.504\pm0.100$\\ $-0.60\pm0.08$} \\
$\Lambda_c^+ \to \Sigma^{*+}\, \eta$ & \makecell{$6.78\pm0.59$\\ $7.00\pm0.55$} & \makecell{$-0.610\pm0.125$\\ $0.52\pm0.17$} & \makecell{$+0.792\pm0.108$\\ $-0.97^{+0.04}_{-0.03}$} \\
$\Lambda_c^+ \to \Sigma^{*+}\, \eta'$ & \multicolumn{3}{c}{kinematically forbidden} \\
$\Lambda_c^+ \to \Xi^{*0}\, K^+$ & \makecell{$4.77\pm0.40$\\ $5.02\pm0.63$} & \makecell{$-0.533\pm0.179$\\ $0.89\pm0.11$} & \makecell{$+0.846\pm0.125$\\ $-1.00^{+0.02}_{-0.00}$} \\
$\Xi_c^0 \to \Sigma^{*+}\, K^-$ & \makecell{$19.57\pm21.34$\\ $5.43\pm0.25$} & \makecell{$-0.867\pm0.638$\\ $-0.65\pm0.03$} & \makecell{$+0.498\pm0.366$\\ $-0.88\pm0.03$} \\
$\Xi_c^0 \to \Sigma^{*0}\, \bar{K}^0$ & \makecell{$5.06\pm0.37$\\ $2.68\pm0.12$} & \makecell{$-0.880\pm0.051$\\ $-0.63\pm0.03$} & \makecell{$+0.475\pm0.103$\\ $-0.89\pm0.03$} \\
$\Xi_c^0 \to \Xi^{*0}\, \pi^0$ & \makecell{$0.94\pm2.76$\\ $5.08\pm0.49$} & \makecell{$+0.996\pm0.691$\\ $-0.97\pm0.03$} & \makecell{$-0.094\pm0.684$\\ $-0.74\pm0.04$} \\
$\Xi_c^0 \to \Xi^{*0}\, \eta$ & \makecell{$1.73\pm3.54$\\ $5.35\pm0.38$} & \makecell{$+0.996\pm0.700$\\ $0.33\pm0.16$} & \makecell{$-0.093\pm0.699$\\ $-0.96^{+0.08}_{-0.04}$} \\
$\Xi_c^0 \to \Xi^{*0}\, \eta'$ & \multicolumn{3}{c}{kinematically forbidden} \\
$\Xi_c^0 \to \Xi^{*-}\, \pi^+$ & \makecell{$5.05\pm2.80$\\ $9.94\pm0.94$} & \makecell{$+0.637\pm0.689$\\ $-0.96\pm0.03$} & \makecell{$+0.771\pm0.691$\\ $-0.74\pm0.04$} \\
$\Xi_c^0 \to \Omega^-\, K^+$ & \makecell{$4.20\pm0.89$\\ $10.78\pm1.06$} & \makecell{$+0.447\pm0.704$\\ $0.75\pm0.16$} & \makecell{$+0.894\pm0.710$\\ $-1.00^{+0.02}_{-0.00}$} \\
$\Xi_c^+ \to \Sigma^{*+}\, \bar{K}^0$ & \makecell{$4.87\pm1.86$\\ $0$} & \makecell{$-0.431\pm0.653$\\ --} & \makecell{$+0.902\pm0.485$\\ --} \\
$\Xi_c^+ \to \Xi^{*0}\, \pi^+$ & \makecell{$4.45\pm1.55$\\ $0$} & \makecell{$-0.400\pm0.637$\\ --} & \makecell{$+0.916\pm0.463$\\ --} \\
\bottomrule
\end{tabular}
\parbox{0.86\linewidth}{\footnotesize $^{a}$The values of $\gamma$ quoted from Ref.~\cite{Geng:2025wfi} (lower entries) are available only in the arXiv version of that article; they are not given in the published version.}
\end{table*}

\begin{table*}[p]
\centering
\renewcommand{\arraystretch}{0.94}
\caption{Same as Table~\ref{tab:gengCF}, for singly Cabibbo-suppressed
decays. The branching fractions are given in units of $10^{-4}$.}
\label{tab:gengSCS}
\setlength{\tabcolsep}{3.5pt}
\scriptsize
\begin{tabular}{lccc}
\toprule
Mode & $\mathcal{B}$ & $\alpha$ & $\gamma$ \\
\midrule
$\Lambda_c^+ \to \Delta^{++}\, \pi^-$ & \makecell{$12.88\pm0.45$\\ $29.4\pm3.8$} & \makecell{$+0.593\pm0.032$\\ $-0.99\pm0.01$} & \makecell{$+0.805\pm0.024$\\ $-0.55\pm0.09$} \\
$\Lambda_c^+ \to \Delta^+\, \pi^0$ & \makecell{$3.35\pm0.50$\\ $19.6\pm2.5$} & \makecell{$-0.497\pm0.099$\\ $-0.99\pm0.01$} & \makecell{$-0.868\pm0.056$\\ $-0.55\pm0.09$} \\
$\Lambda_c^+ \to \Delta^0\, \pi^+$ & \makecell{$10.36\pm0.80$\\ $9.8\pm1.3$} & \makecell{$-0.941\pm0.038$\\ $-0.99\pm0.01$} & \makecell{$+0.339\pm0.116$\\ $-0.55\pm0.09$} \\
$\Lambda_c^+ \to \Sigma^{*+}\, K^0$ & \makecell{$0.36\pm0.38$\\ $2.6\pm0.2$} & \makecell{$+0.991\pm0.465$\\ $0.24\pm0.15$} & \makecell{$+0.132\pm0.469$\\ $-0.89\pm0.03$} \\
$\Lambda_c^+ \to \Sigma^{*0}\, K^+$ & \makecell{$5.00\pm0.65$\\ $1.3\pm0.1$} & \makecell{$-0.617\pm0.309$\\ $0.22\pm0.15$} & \makecell{$+0.787\pm0.264$\\ $-0.88\pm0.03$} \\
$\Xi_c^+ \to \Delta^{++}\, K^-$ & \makecell{$36.26\pm1.27$\\ $40.6\pm3.2$} & \makecell{$+0.612\pm0.033$\\ $-0.92\pm0.03$} & \makecell{$+0.791\pm0.025$\\ $-0.82\pm0.03$} \\
$\Xi_c^+ \to \Delta^+\, \bar{K}^0$ & \makecell{$4.44\pm5.63$\\ $13.2\pm1.0$} & \makecell{$+0.965\pm0.478$\\ $-0.92\pm0.04$} & \makecell{$-0.261\pm0.540$\\ $-0.83\pm0.03$} \\
$\Xi_c^+ \to \Sigma^{*+}\, \pi^0$ & \makecell{$22.68\pm3.06$\\ $12.0\pm1.6$} & \makecell{$-0.829\pm0.188$\\ $-0.99\pm0.01$} & \makecell{$+0.559\pm0.267$\\ $-0.60\pm0.08$} \\
$\Xi_c^+ \to \Sigma^{*0}\, \pi^+$ & \makecell{$37.00\pm7.03$\\ $11.0\pm0.6$} & \makecell{$-0.764\pm0.327$\\ $-0.44\pm0.04$} & \makecell{$+0.645\pm0.357$\\ $-0.60\pm0.08$} \\
$\Xi_c^+ \to \Sigma^{*+}\, \eta$ & \makecell{$6.68\pm2.89$\\ $11.9\pm1.6$} & \makecell{$-0.868\pm0.396$\\ $-0.99\pm0.01$} & \makecell{$+0.496\pm0.466$\\ $-0.97^{+0.04}_{-0.03}$} \\
$\Xi_c^+ \to \Xi^{*0}\, K^+$ & \makecell{$7.96\pm0.58$\\ $6.0\pm0.4$} & \makecell{$-0.775\pm0.062$\\ $0.03\pm0.12$} & \makecell{$+0.632\pm0.082$\\ $-1.00^{+0.02}_{-0.00}$} \\
$\Xi_c^0 \to \Delta^+\, K^-$ & \makecell{$18.94\pm20.79$\\ $4.51\pm0.35$} & \makecell{$-0.944\pm0.685$\\ $-0.92\pm0.03$} & \makecell{$+0.331\pm0.434$\\ $-0.82\pm0.03$} \\
$\Xi_c^0 \to \Delta^0\, \bar{K}^0$ & \makecell{$10.46\pm16.33$\\ $4.51\pm0.35$} & \makecell{$-0.996\pm0.764$\\ $-0.92\pm0.03$} & \makecell{$+0.087\pm0.467$\\ $-0.83\pm0.03$} \\
$\Xi_c^0 \to \Sigma^{*-}\, \pi^+$ & \makecell{$17.20\pm14.77$\\ $8.04\pm1.09$} & \makecell{$+0.728\pm0.673$\\ $-0.99\pm0.01$} & \makecell{$+0.685\pm0.674$\\ $-0.60\pm0.08$} \\
$\Xi_c^0 \to \Sigma^{*+}\, \pi^-$ & \makecell{$15.27\pm16.63$\\ $8.11\pm1.11$} & \makecell{$-0.908\pm0.662$\\ $-0.99\pm0.01$} & \makecell{$+0.419\pm0.400$\\ $-0.60\pm0.08$} \\
$\Xi_c^0 \to \Sigma^{*0}\, \pi^0$ & \makecell{$4.13\pm17.50$\\ $0.83\pm0.04$} & \makecell{$-0.273\pm0.720$\\ $-0.45\pm0.04$} & \makecell{$-0.962\pm0.653$\\ $-0.60\pm0.08$} \\
$\Xi_c^0 \to \Sigma^{*0}\, \eta$ & \makecell{$7.69\pm4.24$\\ $31.78\pm4.28$} & \makecell{$+0.450\pm0.737$\\ $-0.99\pm0.01$} & \makecell{$+0.893\pm0.662$\\ $-0.97^{+0.04}_{-0.03}$} \\
$\Xi_c^0 \to \Xi^{*0}\, K^0$ & \makecell{$2.58\pm4.55$\\ $2.01\pm0.13$} & \makecell{$-0.880\pm0.664$\\ $0.04\pm0.12$} & \makecell{$+0.476\pm0.330$\\ $-1.00^{+0.01}_{-0.00}$} \\
$\Xi_c^0 \to \Xi^{*-}\, K^+$ & \makecell{$6.23\pm2.38$\\ $8.05\pm0.52$} & \makecell{$+0.569\pm0.698$\\ $0.03\pm0.12$} & \makecell{$+0.823\pm0.701$\\ $-1.00^{+0.01}_{-0.00}$} \\
\bottomrule
\end{tabular}
\end{table*}

\begin{table*}[p]
\centering
\renewcommand{\arraystretch}{0.94}
\caption{Same as Table~\ref{tab:gengCF}, for doubly Cabibbo-suppressed
decays. The branching fractions are given in units of $10^{-5}$.}
\label{tab:gengDCS}
\setlength{\tabcolsep}{3.5pt}
\scriptsize
\begin{tabular}{lccc}
\toprule
Mode & $\mathcal{B}$ & $\alpha$ & $\gamma$ \\
\midrule
$\Lambda_c^+ \to \Delta^0\, K^+$ & \makecell{$0.55\pm0.23$\\ --} & \makecell{$-0.455\pm0.665$\\ --} & \makecell{$+0.891\pm0.501$\\ --} \\
$\Lambda_c^+ \to \Delta^+\, K^0$ & \makecell{$0.55\pm0.22$\\ --} & \makecell{$-0.454\pm0.664$\\ --} & \makecell{$+0.891\pm0.500$\\ --} \\
\midrule
$\Xi_c^+ \to \Delta^{++}\, \pi^-$ & \makecell{$26.11\pm0.92$\\ $5.48\pm0.90$} & \makecell{$+0.647\pm0.033$\\ $-0.98\pm0.02$} & \makecell{$+0.762\pm0.028$\\ $-0.55\pm0.09$} \\
$\Xi_c^+ \to \Delta^+\, \pi^0$ & \makecell{$13.28\pm5.27$\\ $3.66\pm0.60$} & \makecell{$-0.877\pm0.141$\\ $-0.98\pm0.02$} & \makecell{$-0.481\pm0.290$\\ $-0.55\pm0.09$} \\
$\Xi_c^+ \to \Delta^0\, \pi^+$ & \makecell{$40.73\pm7.38$\\ $1.82\pm0.30$} & \makecell{$-0.904\pm0.172$\\ $-0.98\pm0.02$} & \makecell{$+0.428\pm0.309$\\ $-0.55\pm0.09$} \\
$\Xi_c^+ \to \Sigma^{*+}\, K^0$ & \makecell{$3.70\pm0.13$\\ $0.45\pm0.02$} & \makecell{$+0.517\pm0.030$\\ $-0.62\pm0.03$} & \makecell{$+0.856\pm0.018$\\ $-0.89\pm0.03$} \\
$\Xi_c^+ \to \Sigma^{*0}\, K^+$ & \makecell{$4.19\pm0.30$\\ $0.27\pm0.01$} & \makecell{$-0.880\pm0.051$\\ $-0.63\pm0.03$} & \makecell{$+0.475\pm0.103$\\ $-0.88\pm0.03$} \\
$\Xi_c^0 \to \Delta^+\, \pi^-$ & \makecell{$14.09\pm15.68$\\ $6.11\pm1.01$} & \makecell{$-0.964\pm0.699$\\ $-0.98\pm0.02$} & \makecell{$+0.266\pm0.457$\\ $-0.55\pm0.09$} \\
$\Xi_c^0 \to \Delta^0\, \pi^0$ & \makecell{$5.81\pm17.85$\\ $12.44\pm2.07$} & \makecell{$-0.687\pm0.777$\\ $-0.98\pm0.02$} & \makecell{$-0.727\pm0.606$\\ $-0.55\pm0.09$} \\
$\Xi_c^0 \to \Delta^-\, \pi^+$ & \makecell{$11.31\pm13.99$\\ $18.44\pm3.05$} & \makecell{$+0.814\pm0.654$\\ $-0.98\pm0.02$} & \makecell{$+0.581\pm0.654$\\ $-0.55\pm0.09$} \\
$\Xi_c^0 \to \Sigma^{*0}\, K^0$ & \makecell{$1.42\pm2.31$\\ $0.76\pm0.03$} & \makecell{$-0.959\pm0.725$\\ $-0.63\pm0.03$} & \makecell{$+0.282\pm0.406$\\ $-0.89\pm0.03$} \\
$\Xi_c^0 \to \Sigma^{*-}\, K^+$ & \makecell{$1.56\pm1.06$\\ $1.52\pm0.07$} & \makecell{$+0.679\pm0.683$\\ $-0.63\pm0.03$} & \makecell{$+0.735\pm0.684$\\ $-0.88\pm0.03$} \\
\bottomrule
\end{tabular}
\end{table*}

\clearpage
\bibliographystyle{modified-apsrev4-2}
\bibliography{reference}

\begin{thebibliography}{24}%
\makeatletter
\providecommand \@ifxundefined [1]{%
 \@ifx{#1\undefined}
}%
\providecommand \@ifnum [1]{%
 \ifnum #1\expandafter \@firstoftwo
 \else \expandafter \@secondoftwo
 \fi
}%
\providecommand \@ifx [1]{%
 \ifx #1\expandafter \@firstoftwo
 \else \expandafter \@secondoftwo
 \fi
}%
\providecommand \natexlab [1]{#1}%
\providecommand \enquote  [1]{``#1''}%
\providecommand \bibnamefont  [1]{#1}%
\providecommand \bibfnamefont [1]{#1}%
\providecommand \citenamefont [1]{#1}%
\providecommand \href@noop [0]{\@secondoftwo}%
\providecommand \href [0]{\begingroup \@sanitize@url \@href}%
\providecommand \@href[1]{\@@startlink{#1}\@@href}%
\providecommand \@@href[1]{\endgroup#1\@@endlink}%
\providecommand \@sanitize@url [0]{\catcode `\\12\catcode `\$12\catcode
  `\&12\catcode `\#12\catcode `\^12\catcode `\_12\catcode `\%12\relax}%
\providecommand \@@startlink[1]{}%
\providecommand \@@endlink[0]{}%
\providecommand \url  [0]{\begingroup\@sanitize@url \@url }%
\providecommand \@url [1]{\endgroup\@href {#1}{\urlprefix }}%
\providecommand \urlprefix  [0]{URL }%
\providecommand \Eprint [0]{\href }%
\providecommand \doibase [0]{https://doi.org/}%
\providecommand \selectlanguage [0]{\@gobble}%
\providecommand \bibinfo  [0]{\@secondoftwo}%
\providecommand \bibfield  [0]{\@secondoftwo}%
\providecommand \translation [1]{[#1]}%
\providecommand \BibitemOpen [0]{}%
\providecommand \bibitemStop [0]{}%
\providecommand \bibitemNoStop [0]{.\EOS\space}%
\providecommand \EOS [0]{\spacefactor3000\relax}%
\providecommand \BibitemShut  [1]{\csname bibitem#1\endcsname}%
\let\auto@bib@innerbib\@empty
\bibitem [{\citenamefont {Li}\ \emph {et~al.}(2026)\citenamefont {Li},
  \citenamefont {Lyu},\ and\ \citenamefont {Zheng}}]{Li:2025nzx}%
  \BibitemOpen
  \bibfield  {author} {\bibinfo {author} {\bibfnamefont {P.-R.}\ \bibnamefont
  {Li}}, \bibinfo {author} {\bibfnamefont {X.-R.}\ \bibnamefont {Lyu}},\ and\
  \bibinfo {author} {\bibfnamefont {Y.}~\bibnamefont {Zheng}},\ }\bibinfo
  {title} {{Experimental overview on the charmed baryon decays*}},\ \href
  {https://doi.org/10.1088/1674-1137/ae1187} {\bibfield  {journal} {\bibinfo
  {journal} {Chin. Phys.}\ }\textbf {\bibinfo {volume} {50}},\ \bibinfo {pages}
  {022002} (\bibinfo {year} {2026})},\ \Eprint
  {https://arxiv.org/abs/2509.19141} {arXiv:2509.19141 [hep-ex]} \BibitemShut
  {NoStop}%
\bibitem [{\citenamefont {Cheng}(2022)}]{Cheng:2021qpd}%
  \BibitemOpen
  \bibfield  {author} {\bibinfo {author} {\bibfnamefont {H.-Y.}\ \bibnamefont
  {Cheng}},\ }\bibinfo {title} {{Charmed baryon physics circa 2021}},\ \href
  {https://doi.org/10.1016/j.cjph.2022.06.021} {\bibfield  {journal} {\bibinfo
  {journal} {Chin. J. Phys.}\ }\textbf {\bibinfo {volume} {78}},\ \bibinfo
  {pages} {324} (\bibinfo {year} {2022})},\ \Eprint
  {https://arxiv.org/abs/2109.01216} {arXiv:2109.01216 [hep-ph]} \BibitemShut
  {NoStop}%
\bibitem [{\citenamefont {Zhong}\ \emph
  {et~al.}(2024{\natexlab{a}})\citenamefont {Zhong}, \citenamefont {Xu},\ and\
  \citenamefont {Cheng}}]{Zhong:2024zme}%
  \BibitemOpen
  \bibfield  {author} {\bibinfo {author} {\bibfnamefont {H.}~\bibnamefont
  {Zhong}}, \bibinfo {author} {\bibfnamefont {F.}~\bibnamefont {Xu}},\ and\
  \bibinfo {author} {\bibfnamefont {H.-Y.}\ \bibnamefont {Cheng}},\ }\href@noop
  {} {\bibinfo {title} {{Topological Diagrams and Hadronic Weak Decays of
  Charmed Baryons}}} (\bibinfo {year} {2024}{\natexlab{a}}),\ \Eprint
  {https://arxiv.org/abs/2401.15926} {arXiv:2401.15926 [hep-ph]} \BibitemShut
  {NoStop}%
\bibitem [{\citenamefont {Zhong}\ \emph
  {et~al.}(2024{\natexlab{b}})\citenamefont {Zhong}, \citenamefont {Xu},\ and\
  \citenamefont {Cheng}}]{Zhong:2024qqs}%
  \BibitemOpen
  \bibfield  {author} {\bibinfo {author} {\bibfnamefont {H.}~\bibnamefont
  {Zhong}}, \bibinfo {author} {\bibfnamefont {F.}~\bibnamefont {Xu}},\ and\
  \bibinfo {author} {\bibfnamefont {H.-Y.}\ \bibnamefont {Cheng}},\ }\bibinfo
  {title} {{Analysis of hadronic weak decays of charmed baryons in the
  topological diagrammatic approach}},\ \href
  {https://doi.org/10.1103/PhysRevD.109.114027} {\bibfield  {journal} {\bibinfo
   {journal} {Phys. Rev. D}\ }\textbf {\bibinfo {volume} {109}},\ \bibinfo
  {pages} {114027} (\bibinfo {year} {2024}{\natexlab{b}})},\ \Eprint
  {https://arxiv.org/abs/2404.01350} {arXiv:2404.01350 [hep-ph]} \BibitemShut
  {NoStop}%
\bibitem [{\citenamefont {Cheng}\ \emph
  {et~al.}(2025{\natexlab{a}})\citenamefont {Cheng}, \citenamefont {Xu},\ and\
  \citenamefont {Zhong}}]{Cheng:2024lsn}%
  \BibitemOpen
  \bibfield  {author} {\bibinfo {author} {\bibfnamefont {H.-Y.}\ \bibnamefont
  {Cheng}}, \bibinfo {author} {\bibfnamefont {F.}~\bibnamefont {Xu}},\ and\
  \bibinfo {author} {\bibfnamefont {H.}~\bibnamefont {Zhong}},\ }\bibinfo
  {title} {{Hadronic weak decays of charmed baryons in the topological
  diagrammatic approach: An update}},\ \href
  {https://doi.org/10.1103/PhysRevD.111.034011} {\bibfield  {journal} {\bibinfo
   {journal} {Phys. Rev. D}\ }\textbf {\bibinfo {volume} {111}},\ \bibinfo
  {pages} {034011} (\bibinfo {year} {2025}{\natexlab{a}})},\ \Eprint
  {https://arxiv.org/abs/2410.04675} {arXiv:2410.04675 [hep-ph]} \BibitemShut
  {NoStop}%
\bibitem [{\citenamefont {Cheng}\ \emph
  {et~al.}(2025{\natexlab{b}})\citenamefont {Cheng}, \citenamefont {Xu},\ and\
  \citenamefont {Zhong}}]{Cheng:2025oyr}%
  \BibitemOpen
  \bibfield  {author} {\bibinfo {author} {\bibfnamefont {H.-Y.}\ \bibnamefont
  {Cheng}}, \bibinfo {author} {\bibfnamefont {F.}~\bibnamefont {Xu}},\ and\
  \bibinfo {author} {\bibfnamefont {H.}~\bibnamefont {Zhong}},\ }\bibinfo
  {title} {{CP violation in hadronic weak decays of charmed baryons in the
  topological diagrammatic approach}},\ \href
  {https://doi.org/10.1103/n8fk-v7r8} {\bibfield  {journal} {\bibinfo
  {journal} {Phys. Rev. D}\ }\textbf {\bibinfo {volume} {112}},\ \bibinfo
  {pages} {054022} (\bibinfo {year} {2025}{\natexlab{b}})},\ \Eprint
  {https://arxiv.org/abs/2505.07150} {arXiv:2505.07150 [hep-ph]} \BibitemShut
  {NoStop}%
\bibitem [{\citenamefont {Wu}\ \emph {et~al.}(2026)\citenamefont {Wu},
  \citenamefont {Xu},\ and\ \citenamefont {Cheng}}]{Wu:2026bvc}%
  \BibitemOpen
  \bibfield  {author} {\bibinfo {author} {\bibfnamefont {Y.}~\bibnamefont
  {Wu}}, \bibinfo {author} {\bibfnamefont {F.}~\bibnamefont {Xu}},\ and\
  \bibinfo {author} {\bibfnamefont {H.-Y.}\ \bibnamefont {Cheng}},\ }\bibinfo
  {title} {{Topological diagram analysis of charmed baryon decays with vector
  mesons}},\ \href {https://doi.org/10.1103/fx2d-84xg} {\bibfield  {journal}
  {\bibinfo  {journal} {Phys. Rev. D}\ }\textbf {\bibinfo {volume} {114}},\
  \bibinfo {pages} {034013} (\bibinfo {year} {2026})},\ \Eprint
  {https://arxiv.org/abs/2605.28410} {arXiv:2605.28410 [hep-ph]} \BibitemShut
  {NoStop}%
\bibitem [{\citenamefont {Korner}(1971)}]{Korner:1970xq}%
  \BibitemOpen
  \bibfield  {author} {\bibinfo {author} {\bibfnamefont {J.~G.}\ \bibnamefont
  {Korner}},\ }\bibinfo {title} {{Octet behaviour of single-particle matrix
  elements $ \langle B'|H_W|B\rangle $ and $\langle M'|H_W|M\rangle$ using a
  weak current current quark Hamiltonian}},\ \href
  {https://doi.org/10.1016/0550-3213(71)90538-4} {\bibfield  {journal}
  {\bibinfo  {journal} {Nucl. Phys. B}\ }\textbf {\bibinfo {volume} {25}},\
  \bibinfo {pages} {282} (\bibinfo {year} {1971})}\BibitemShut {NoStop}%
\bibitem [{\citenamefont {Pati}\ and\ \citenamefont {Woo}(1971)}]{Pati:1970fg}%
  \BibitemOpen
  \bibfield  {author} {\bibinfo {author} {\bibfnamefont {J.~C.}\ \bibnamefont
  {Pati}}\ and\ \bibinfo {author} {\bibfnamefont {C.~H.}\ \bibnamefont {Woo}},\
  }\bibinfo {title} {{$\Delta I$ = 1/2 rule with fermion quarks}},\ \href
  {https://doi.org/10.1103/PhysRevD.3.2920} {\bibfield  {journal} {\bibinfo
  {journal} {Phys. Rev. D}\ }\textbf {\bibinfo {volume} {3}},\ \bibinfo {pages}
  {2920} (\bibinfo {year} {1971})}\BibitemShut {NoStop}%
\bibitem [{\citenamefont {Wang}\ \emph {et~al.}()\citenamefont {Wang},
  \citenamefont {Lai},\ and\ \citenamefont {Yu}}]{Wang:2026kpw}%
  \BibitemOpen
  \bibfield  {author} {\bibinfo {author} {\bibfnamefont {D.}~\bibnamefont
  {Wang}}, \bibinfo {author} {\bibfnamefont {Y.-X.}\ \bibnamefont {Lai}},\ and\
  \bibinfo {author} {\bibfnamefont {F.-S.}\ \bibnamefont {Yu}},\ }\href@noop {}
  {\bibinfo {title} {{Challenging the Korner-Pati-Woo Theorem in Charmed Baryon
  Decays}}},\ \Eprint {https://arxiv.org/abs/2611.27716} {arXiv:2611.27716
  [hep-ph]} \BibitemShut {NoStop}%
\bibitem [{\citenamefont {Kohara}(1991)}]{Kohara:1991ug}%
  \BibitemOpen
  \bibfield  {author} {\bibinfo {author} {\bibfnamefont {Y.}~\bibnamefont
  {Kohara}},\ }\bibinfo {title} {{Quark diagram analysis of charmed baryon
  decays}},\ \href {https://doi.org/10.1103/PhysRevD.44.2799} {\bibfield
  {journal} {\bibinfo  {journal} {Phys. Rev. D}\ }\textbf {\bibinfo {volume}
  {44}},\ \bibinfo {pages} {2799} (\bibinfo {year} {1991})}\BibitemShut
  {NoStop}%
\bibitem [{\citenamefont {Chau}\ \emph {et~al.}(1996)\citenamefont {Chau},
  \citenamefont {Cheng},\ and\ \citenamefont {Tseng}}]{Chau:1995gk}%
  \BibitemOpen
  \bibfield  {author} {\bibinfo {author} {\bibfnamefont {L.-L.}\ \bibnamefont
  {Chau}}, \bibinfo {author} {\bibfnamefont {H.-Y.}\ \bibnamefont {Cheng}},\
  and\ \bibinfo {author} {\bibfnamefont {B.}~\bibnamefont {Tseng}},\ }\bibinfo
  {title} {{Analysis of two-body decays of charmed baryons using the quark
  diagram scheme}},\ \href {https://doi.org/10.1103/PhysRevD.54.2132}
  {\bibfield  {journal} {\bibinfo  {journal} {Phys. Rev. D}\ }\textbf {\bibinfo
  {volume} {54}},\ \bibinfo {pages} {2132} (\bibinfo {year} {1996})},\ \Eprint
  {https://arxiv.org/abs/hep-ph/9508382} {arXiv:hep-ph/9508382} \BibitemShut
  {NoStop}%
\bibitem [{\citenamefont {Wang}(2024)}]{Wang:2024nxb}%
  \BibitemOpen
  \bibfield  {author} {\bibinfo {author} {\bibfnamefont {D.}~\bibnamefont
  {Wang}},\ }\bibinfo {title} {{Topological diagram analysis of
  $\overline{B}_c{\rightarrow}B_{10}M$ decays in the SU(3)F limit and
  beyond}},\ \href {https://doi.org/10.1016/j.physletb.2024.139039} {\bibfield
  {journal} {\bibinfo  {journal} {Phys. Lett. B}\ }\textbf {\bibinfo {volume}
  {858}},\ \bibinfo {pages} {139039} (\bibinfo {year} {2024})},\ \Eprint
  {https://arxiv.org/abs/2408.02015} {arXiv:2408.02015 [hep-ph]} \BibitemShut
  {NoStop}%
\bibitem [{\citenamefont {Geng}\ \emph {et~al.}(2025)\citenamefont {Geng},
  \citenamefont {Liu},\ and\ \citenamefont {Liu}}]{Geng:2025wfi}%
  \BibitemOpen
  \bibfield  {author} {\bibinfo {author} {\bibfnamefont {C.-Q.}\ \bibnamefont
  {Geng}}, \bibinfo {author} {\bibfnamefont {C.-W.}\ \bibnamefont {Liu}},\ and\
  \bibinfo {author} {\bibfnamefont {S.-L.}\ \bibnamefont {Liu}},\ }\bibinfo
  {title} {{Two-body charmed baryon nonleptonic weak decays with decuplet
  baryon involving SU(3)$_{F}$ -breaking effects}},\ \href
  {https://doi.org/10.1007/JHEP07(2025)151} {\bibfield  {journal} {\bibinfo
  {journal} {JHEP}\ }\textbf {\bibinfo {volume} {07}},\ \bibinfo {pages}
  {151}},\ \Eprint {https://arxiv.org/abs/2501.17237} {arXiv:2501.17237
  [hep-ph]} \BibitemShut {NoStop}%
\bibitem [{\citenamefont {Takahashi}\ \emph {et~al.}(2026)\citenamefont
  {Takahashi} \emph {et~al.}}]{ParticleDataGroup:2026pmf}%
  \BibitemOpen
  \bibfield  {author} {\bibinfo {author} {\bibfnamefont {F.}~\bibnamefont
  {Takahashi}} \emph {et~al.} (\bibinfo {collaboration} {Particle Data
  Group}),\ }\bibinfo {title} {{Review of Particle Physics}},\ \href
  {https://doi.org/10.1142/s0217751x26300115} {\bibfield  {journal} {\bibinfo
  {journal} {Int. J. Mod. Phys. A}\ }\textbf {\bibinfo {volume} {41}},\
  \bibinfo {pages} {2630011} (\bibinfo {year} {2026})}\BibitemShut {NoStop}%
\bibitem [{\citenamefont {Ablikim}\ \emph
  {et~al.}(2025{\natexlab{a}})\citenamefont {Ablikim} \emph
  {et~al.}}]{BESIII:2024mbf}%
  \BibitemOpen
  \bibfield  {author} {\bibinfo {author} {\bibfnamefont {M.}~\bibnamefont
  {Ablikim}} \emph {et~al.} (\bibinfo {collaboration} {BESIII}),\ }\bibinfo
  {title} {{Observation of $\Lambda_c^+\to \Lambda a_0(980)^+$ and Evidence for
  $\Sigma(1380)^+$ in $\Lambda_c^+\to\Lambda \pi^+\eta$}},\ \href
  {https://doi.org/10.1103/PhysRevLett.134.021901} {\bibfield  {journal}
  {\bibinfo  {journal} {Phys. Rev. Lett.}\ }\textbf {\bibinfo {volume} {134}},\
  \bibinfo {pages} {021901} (\bibinfo {year} {2025}{\natexlab{a}})},\ \Eprint
  {https://arxiv.org/abs/2407.12270} {arXiv:2407.12270 [hep-ex]} \BibitemShut
  {NoStop}%
\bibitem [{\citenamefont {Zeng}\ \emph {et~al.}(2025)\citenamefont {Zeng},
  \citenamefont {Xu},\ and\ \citenamefont {Gu}}]{Zeng:2025omc}%
  \BibitemOpen
  \bibfield  {author} {\bibinfo {author} {\bibfnamefont {S.}~\bibnamefont
  {Zeng}}, \bibinfo {author} {\bibfnamefont {F.}~\bibnamefont {Xu}},\ and\
  \bibinfo {author} {\bibfnamefont {Y.}~\bibnamefont {Gu}},\ }\bibinfo {title}
  {{The Benchmark Mode $\Omega_c \to \Omega^-\pi^+$ and Its Related
  Processes}},\ \href {https://doi.org/10.1140/epjc/s10052-025-13886-8}
  {\bibfield  {journal} {\bibinfo  {journal} {Eur. Phys. J. C}\ }\textbf
  {\bibinfo {volume} {85}},\ \bibinfo {pages} {184} (\bibinfo {year} {2025})},\
  \Eprint {https://arxiv.org/abs/2406.02097} {arXiv:2406.02097 [hep-ph]}
  \BibitemShut {NoStop}%
\bibitem [{\citenamefont {Cheng}(1997)}]{Cheng:1997zz}%
  \BibitemOpen
  \bibfield  {author} {\bibinfo {author} {\bibfnamefont {H.-Y.}\ \bibnamefont
  {Cheng}},\ }\bibinfo {title} {{Nonleptonic weak decays of bottom baryons}},\
  \href {https://doi.org/10.1103/PhysRevD.56.2799} {\bibfield  {journal}
  {\bibinfo  {journal} {Phys. Rev. D}\ }\textbf {\bibinfo {volume} {56}},\
  \bibinfo {pages} {2799} (\bibinfo {year} {1997})},\ \bibinfo {note}
  {[Erratum: Phys. Rev. D 99, 079901 (2019)]},\ \Eprint
  {https://arxiv.org/abs/hep-ph/9612223} {arXiv:hep-ph/9612223 [hep-ph]}
  \BibitemShut {NoStop}%
\bibitem [{\citenamefont {Xu}\ and\ \citenamefont {Kamal}(1992)}]{Xu:1992sw}%
  \BibitemOpen
  \bibfield  {author} {\bibinfo {author} {\bibfnamefont {Q.~P.}\ \bibnamefont
  {Xu}}\ and\ \bibinfo {author} {\bibfnamefont {A.~N.}\ \bibnamefont {Kamal}},\
  }\bibinfo {title} {{The Nonleptonic charmed baryon decays: $B_c\to B(3/2^+$,
  decuplet$) + P(0^-)$ or $V(1^-)$}},\ \href
  {https://doi.org/10.1103/PhysRevD.46.3836} {\bibfield  {journal} {\bibinfo
  {journal} {Phys. Rev. D}\ }\textbf {\bibinfo {volume} {46}},\ \bibinfo
  {pages} {3836} (\bibinfo {year} {1992})}\BibitemShut {NoStop}%
\bibitem [{\citenamefont {Ablikim}\ \emph {et~al.}(2023)\citenamefont {Ablikim}
  \emph {et~al.}}]{BESIII:2023ajr}%
  \BibitemOpen
  \bibfield  {author} {\bibinfo {author} {\bibfnamefont {M.}~\bibnamefont
  {Ablikim}} \emph {et~al.} (\bibinfo {collaboration} {BESIII}),\ }\bibinfo
  {title} {{Precision measurements of $D_s^+\to \eta e^+\nu e$ and $D_s^+\to
  \eta' e^+ \nu e$}},\ \href {https://doi.org/10.1103/PhysRevD.108.092003}
  {\bibfield  {journal} {\bibinfo  {journal} {Phys. Rev. D}\ }\textbf {\bibinfo
  {volume} {108}},\ \bibinfo {pages} {092003} (\bibinfo {year} {2023})},\
  \Eprint {https://arxiv.org/abs/2306.05194} {arXiv:2306.05194 [hep-ex]}
  \BibitemShut {NoStop}%
\bibitem [{\citenamefont {Ablikim}\ \emph {et~al.}(2024)\citenamefont {Ablikim}
  \emph {et~al.}}]{BESIII:2023gbn}%
  \BibitemOpen
  \bibfield  {author} {\bibinfo {author} {\bibfnamefont {M.}~\bibnamefont
  {Ablikim}} \emph {et~al.} (\bibinfo {collaboration} {BESIII}),\ }\bibinfo
  {title} {{Observation of $D_s^+\to\eta' \mu^+ \nu_\mu$, Precision Test of
  Lepton Flavor Universality with $D_s^+\to\eta^{(')}\ell^+ \nu_\ell$, and
  First Measurements of $D_s^+\to \eta^{(')} \mu^+ \nu_\mu$ Decay Dynamics}},\
  \href {https://doi.org/10.1103/PhysRevLett.132.091802} {\bibfield  {journal}
  {\bibinfo  {journal} {Phys. Rev. Lett.}\ }\textbf {\bibinfo {volume} {132}},\
  \bibinfo {pages} {091802} (\bibinfo {year} {2024})},\ \Eprint
  {https://arxiv.org/abs/2307.12852} {arXiv:2307.12852 [hep-ex]} \BibitemShut
  {NoStop}%
\bibitem [{\citenamefont {Ablikim}\ \emph
  {et~al.}(2025{\natexlab{b}})\citenamefont {Ablikim} \emph
  {et~al.}}]{BESIII:2024njj}%
  \BibitemOpen
  \bibfield  {author} {\bibinfo {author} {\bibfnamefont {M.}~\bibnamefont
  {Ablikim}} \emph {et~al.} (\bibinfo {collaboration} {BESIII}),\ }\bibinfo
  {title} {{Observation of $D^+\to {\eta}' {\mu}^+{\nu}_{\mu}$ and First
  Experimental Study of $D^+\to \eta'{\ell}^+ {\nu}_{\ell}$ Decay Dynamics}},\
  \href {https://doi.org/10.1103/PhysRevLett.134.111801} {\bibfield  {journal}
  {\bibinfo  {journal} {Phys. Rev. Lett.}\ }\textbf {\bibinfo {volume} {134}},\
  \bibinfo {pages} {111801} (\bibinfo {year} {2025}{\natexlab{b}})},\ \Eprint
  {https://arxiv.org/abs/2410.08603} {arXiv:2410.08603 [hep-ex]} \BibitemShut
  {NoStop}%
\bibitem [{\citenamefont {Feldmann}\ \emph {et~al.}(1998)\citenamefont
  {Feldmann}, \citenamefont {Kroll},\ and\ \citenamefont
  {Stech}}]{Feldmann:1998vh}%
  \BibitemOpen
  \bibfield  {author} {\bibinfo {author} {\bibfnamefont {T.}~\bibnamefont
  {Feldmann}}, \bibinfo {author} {\bibfnamefont {P.}~\bibnamefont {Kroll}},\
  and\ \bibinfo {author} {\bibfnamefont {B.}~\bibnamefont {Stech}},\ }\bibinfo
  {title} {{Mixing and decay constants of pseudoscalar mesons}},\ \href
  {https://doi.org/10.1103/PhysRevD.58.114006} {\bibfield  {journal} {\bibinfo
  {journal} {Phys. Rev. D}\ }\textbf {\bibinfo {volume} {58}},\ \bibinfo
  {pages} {114006} (\bibinfo {year} {1998})}\BibitemShut {NoStop}%
\bibitem [{\citenamefont {Hsiao}\ \emph {et~al.}(2020)\citenamefont {Hsiao},
  \citenamefont {Yi}, \citenamefont {Cai},\ and\ \citenamefont
  {Zhao}}]{Hsiao:2020eqs}%
  \BibitemOpen
  \bibfield  {author} {\bibinfo {author} {\bibfnamefont {Y.~K.}\ \bibnamefont
  {Hsiao}}, \bibinfo {author} {\bibfnamefont {Q.}~\bibnamefont {Yi}}, \bibinfo
  {author} {\bibfnamefont {S.-T.}\ \bibnamefont {Cai}},\ and\ \bibinfo {author}
  {\bibfnamefont {H.~J.}\ \bibnamefont {Zhao}},\ }\bibinfo {title} {{Two-body
  charmed baryon decays involving decuplet baryon in the quark-diagram
  scheme}},\ \href {https://doi.org/10.1140/epjc/s10052-020-08659-4} {\bibfield
   {journal} {\bibinfo  {journal} {Eur. Phys. J. C}\ }\textbf {\bibinfo
  {volume} {80}},\ \bibinfo {pages} {1067} (\bibinfo {year} {2020})},\ \Eprint
  {https://arxiv.org/abs/2006.15291} {arXiv:2006.15291 [hep-ph]} \BibitemShut
  {NoStop}%
\end{thebibliography}%
\end{document}